\documentclass{article} 
\ifdefined\XeTeXrevision\else\ifdefined\pdfoutput\pdfoutput=1\fi\fi
\usepackage[T1]{fontenc}
\usepackage{afterquery}

\usepackage{amsmath,amssymb}
\usepackage{booktabs}
\usepackage{tabularx}
\usepackage{colortbl}
\usepackage{graphicx}
\usepackage{tikz}
\usetikzlibrary{positioning,arrows.meta,shapes.geometric,fit,backgrounds}
\definecolor{fground}{HTML}{F3F4F6}
\definecolor{fline}{HTML}{C4CAD3}
\definecolor{fink}{HTML}{1A1E24}
\definecolor{finkb}{HTML}{4D5866}
\definecolor{finkc}{HTML}{7D8794}
\definecolor{tierA}{HTML}{256ABF}
\definecolor{tierB}{HTML}{3987E5}
\definecolor{tierC}{HTML}{6DA7EC}
\definecolor{hardc}{HTML}{E34948}
\definecolor{softc}{HTML}{1BAF7A}

\newcommand{\fs}[1]{{\fontsize{6}{7}\selectfont\color{finkb}#1}}
\newcommand{\fq}[1]{{\fontsize{6}{7}\selectfont\itshape\color{finkb}#1}}
\newcommand{\fh}[1]{{\fontsize{6.5}{7.5}\selectfont\color{fink}#1}}

\newcommand{\fmx}[1]{{\fontsize{5}{6}\selectfont\ttfamily\color{fink}#1}}
\newcommand{\fmm}[1]{{\fontsize{5.5}{6.5}\selectfont\ttfamily\color{fink}#1}}
\newcommand{\cok}{{\fontsize{6.5}{7}\selectfont\color{softc}$\checkmark$}}
\newcommand{\cbad}{{\fontsize{6.5}{7}\selectfont\color{hardc}$\times$}}

\tikzset{
  fbox/.style={draw=fline, fill=white, rounded corners=1.5pt, align=center, inner sep=2pt, line width=0.4pt, text=fink},
  fsoft/.style={fbox, fill=fground},
  fcont/.style={draw=fline, fill=fground, rounded corners=2.5pt, line width=0.4pt},
  fcontw/.style={draw=fline, fill=white, rounded corners=2.5pt, line width=0.4pt},
  farr/.style={-{Latex[length=1.4mm,width=1.1mm]}, finkc, line width=0.5pt},
  farrs/.style={-{Latex[length=1.6mm,width=1.3mm]}, finkb, line width=0.7pt},
  fcirc/.style={circle, minimum size=4.2mm, inner sep=0pt, text=white, font=\scriptsize\bfseries},
  flab/.style={font=\fontsize{6.5}{7.5}\selectfont, text=finkc, inner sep=0pt},
  fpanel/.style={font=\scriptsize\bfseries, text=fink, inner sep=0pt, anchor=south west},
  pics/doc/.style={code={
    \draw[fill=white, draw=finkb, line width=0.4pt] (0,0) -- (0,7.5) -- (4.3,7.5) -- (6,5.8) -- (6,0) -- cycle;
    \draw[finkb, line width=0.4pt] (4.3,7.5) -- (4.3,5.8) -- (6,5.8);
    \foreach \y in {1.3,2.6,3.9} \draw[finkc, line width=0.4pt] (1,\y) -- (5,\y);
    \draw[finkc, line width=0.4pt] (1,5.2) -- (3.6,5.2);
  }},
  pics/robot/.style={code={
    \draw[fill=white, draw=finkb, line width=0.45pt, rounded corners=0.8mm] (-3.4,-2.6) rectangle (3.4,2.6);
    \fill[tierB] (-1.4,0.4) circle (0.7); \fill[tierB] (1.4,0.4) circle (0.7);
    \draw[finkb, line width=0.45pt] (-1.2,-1.3) -- (1.2,-1.3);
    \draw[finkb, line width=0.45pt] (0,2.6) -- (0,3.6); \fill[finkb] (0,3.8) circle (0.45);
    \draw[finkb, line width=0.45pt] (-3.4,-0.4) -- (-4.2,-0.4) (3.4,-0.4) -- (4.2,-0.4);
  }},
  pics/browser/.style={code={
    \draw[fill=white, draw=finkb, line width=0.4pt, rounded corners=0.5pt] (0,0) rectangle (11,7.5);
    \fill[fground] (0,6.1) rectangle (11,7.5); \draw[finkb, line width=0.3pt] (0,6.1) -- (11,6.1);
    \foreach \x in {0.9,1.9,2.9} \fill[finkc] (\x,6.8) circle (0.28);
    \fill[tierC!45] (0.9,4.6) rectangle (10.1,5.5);
    \foreach \y in {3.4,2.3,1.2} { \draw[finkc, line width=0.3pt] (0.9,\y) -- (10.1,\y); }
    \foreach \x in {4.2,7.2} \draw[finkc, line width=0.3pt] (\x,0.6) -- (\x,5.5);
  }},
  pics/db/.style={code={
    \path[fill=white, draw=finkb, line width=0.45pt] (-3.2,2.6) -- (-3.2,-2.6) arc (180:360:3.2 and 1.1) -- (3.2,2.6) arc (0:180:3.2 and 1.1) -- cycle;
    \draw[finkb, line width=0.45pt] (-3.2,2.6) arc (180:360:3.2 and 1.1);
    \draw[finkc, line width=0.35pt] (-3.2,0.6) arc (180:360:3.2 and 1.1);
    \draw[finkc, line width=0.35pt] (-3.2,-1.2) arc (180:360:3.2 and 1.1);
  }},
  pics/key/.style={code={
    \draw[finkb, line width=0.5pt] (0,0) circle (0.85);
    \draw[finkb, line width=0.5pt] (0.85,0) -- (3.1,0) (2.2,0) -- (2.2,-0.75) (2.8,0) -- (2.8,-0.75);
  }},
  pics/empty/.style={code={
    \node[inner sep=0pt, font=\fontsize{7}{7}\selectfont, text=finkb] at (1.4,0) {$\varnothing\!\Rightarrow\!0$};
  }},
  pics/redo/.style={code={
    \node[inner sep=0pt, font=\fontsize{9}{9}\selectfont, text=finkb] at (1.3,0) {$\circlearrowleft$};
  }},
  pics/tables/.style={code={
    \draw[finkb, line width=0.35pt, fill=white] (0,0) rectangle (3.4,4); \fill[tierC!45] (0,3.1) rectangle (3.4,4);
    \foreach \y in {1,2} \draw[finkc, line width=0.3pt] (0,\y) -- (3.4,\y);
    \node[inner sep=0pt, font=\fontsize{6}{6}\selectfont, text=finkc] at (4.9,2) {or};
    \draw[finkb, line width=0.35pt, fill=white] (6.4,2.4) rectangle (9.4,4); \fill[tierC!45] (6.4,3.3) rectangle (9.4,4);
    \draw[finkb, line width=0.35pt, fill=white] (6.4,0) rectangle (9.4,1.6); \fill[tierC!45] (6.4,0.9) rectangle (9.4,1.6);
  }},
}

\tikzset{
  pics/person/.style={code={
    \draw[fill=white, draw=finkb, line width=0.45pt] (0,1.6) circle (1.15);
    \draw[fill=white, draw=finkb, line width=0.45pt] (-2.3,-2.2) -- (-2.3,-1) arc (180:0:2.3 and 2) -- (2.3,-2.2) -- cycle;
  }},
  pics/gear/.style={code={
    \foreach \a in {0,45,...,315} \draw[finkb, line width=0.7pt] (\a:1.5) -- (\a:2.3);
    \draw[fill=white, draw=finkb, line width=0.45pt] (0,0) circle (1.6);
    \draw[fill=fground, draw=finkb, line width=0.45pt] (0,0) circle (0.6);
  }},
  pics/robotsm/.style={code={
    \draw[fill=white, draw=finkb, line width=0.45pt, rounded corners=0.6mm] (-2.4,-1.9) rectangle (2.4,1.9);
    \fill[tierB] (-1,0.3) circle (0.5); \fill[tierB] (1,0.3) circle (0.5);
    \draw[finkb, line width=0.4pt] (-0.9,-0.9) -- (0.9,-0.9);
    \draw[finkb, line width=0.4pt] (0,1.9) -- (0,2.7); \fill[finkb] (0,2.9) circle (0.35);
  }},
  pics/docsm/.style={code={
    \draw[fill=white, draw=finkb, line width=0.4pt] (-2,-2.6) -- (-2,2.6) -- (0.9,2.6) -- (2,1.5) -- (2,-2.6) -- cycle;
    \draw[finkb, line width=0.4pt] (0.9,2.6) -- (0.9,1.5) -- (2,1.5);
    \foreach \y in {-1.7,-0.8,0.1} \draw[finkc, line width=0.35pt] (-1.3,\y) -- (1.3,\y);
  }},
  pics/doctrio/.style={code={
    \pic at (0,0.6) {docsm};
    \node[inner sep=0pt, anchor=north, font=\fontsize{5}{5}\selectfont] at (0,-2.4) {{\color{softc}$\checkmark$}{\color{hardc}$\times\times$}};
  }},
  pics/doclock/.style={code={
    \pic at (0,0.6) {docsm};
    \draw[fill=finkb, draw=finkb, line width=0.3pt, rounded corners=0.2pt] (0.6,-3) rectangle (2.6,-1.6);
    \draw[finkb, line width=0.45pt] (1.05,-1.6) -- (1.05,-0.9) arc (180:0:0.55) -- (2.15,-1.6);
  }},
  pics/magnifier/.style={code={
    \draw[fill=white, draw=finkb, line width=0.5pt] (-0.6,0.6) circle (1.7);
    \draw[finkb, line width=0.9pt] (0.6,-0.6) -- (2.3,-2.3);
    \foreach \y in {0.2,1} \draw[finkc, line width=0.3pt] (-1.5,\y) -- (0.3,\y);
  }},
  pics/scale/.style={code={
    \draw[finkb, line width=0.45pt] (0,-2) -- (0,1.9) (-2,1.2) -- (2,1.2) (-1.2,-2) -- (1.2,-2);
    \draw[finkb, line width=0.4pt] (-2,1.2) -- (-2.6,-0.5) -- (-1.4,-0.5) -- cycle;
    \draw[finkb, line width=0.4pt] (2,1.2) -- (1.4,-0.5) -- (2.6,-0.5) -- cycle;
  }},
  pics/dice/.style={code={
    \draw[fill=white, draw=finkb, line width=0.45pt, rounded corners=0.5mm] (-2.2,-2.2) rectangle (2.2,2.2);
    \foreach \p in {(-1.1,1.1),(0,0),(1.1,-1.1)} \fill[finkb] \p circle (0.45);
  }},
  pics/tiers/.style={code={
    \foreach \y/\c/\t in {1.9/tierC/C, 0/tierB/B, -1.9/tierA/A} \node[circle, fill=\c, text=white, minimum size=1.8mm, inner sep=0pt, font=\fontsize{4.2}{4.2}\selectfont\bfseries] at (0,\y) {\t};
  }},
  pics/bars/.style={code={
    \draw[finkc, line width=0.35pt] (-2.4,-2.2) -- (2.6,-2.2);
    \fill[tierA] (-2,-2.2) rectangle (-0.9,2); \fill[tierB] (-0.4,-2.2) rectangle (0.7,0.6); \fill[tierC] (1.2,-2.2) rectangle (2.3,-0.4);
  }},
  pics/trio/.style={code={
    \foreach \y/\g in {1.9/{\color{softc}$\checkmark$}, 0/{\color{hardc}$\times$}, -1.9/{\color{hardc}$\times$}} {
      \draw[fill=white, draw=fline, line width=0.3pt, rounded corners=0.3pt] (-2.3,\y-0.8) rectangle (2.3,\y+0.8);
      \node[inner sep=0pt, font=\fontsize{5}{5}\selectfont] at (0,\y) {\g}; }
  }},
  pics/terminal/.style={code={
    \draw[fill=fink, draw=fink, line width=0.3pt, rounded corners=0.4mm] (-2.6,-2) rectangle (2.6,2);
    \node[inner sep=0pt, font=\fontsize{5.5}{5.5}\selectfont\ttfamily, text=white] at (0,0) {\$\_};
  }},
  pics/ship/.style={code={
    \draw[fill=white, draw=finkb, line width=0.4pt, rounded corners=0.3mm] (-2.6,-2.2) rectangle (2.6,2.2);
    \draw[finkb, line width=0.4pt] (-2.6,0.9) -- (2.6,0.9);
    \node[inner sep=0pt, font=\fontsize{4}{4}\selectfont\ttfamily, text=finkb] at (0,1.55) {run.sh};
    \node[inner sep=0pt, font=\fontsize{5}{5}\selectfont, text=softc] at (0,-0.7) {$\checkmark$};
  }},
}

\usepackage{hyperref}
\usepackage{url}
\usepackage{longtable}
\usepackage{needspace}

\graphicspath{{figs/}{./}}

\newcommand{\bench}{NL2FullStack}
\newcommand{\code}[1]{\texttt{#1}}
\newcolumntype{L}{>{\raggedright\arraybackslash}X}

\tikzset{
  wbox/.style={draw, rounded corners=2pt, align=center, font=\scriptsize,
               inner sep=3pt, minimum height=6.5mm, fill=gray!8},
  wtier/.style={wbox, fill=blue!7},
  wlayer/.style={draw, rounded corners=2pt, align=center, font=\scriptsize, inner sep=3pt, minimum width=30mm, minimum height=7mm, fill=white},
  whuman/.style={wbox, fill=orange!12},
  wmodel/.style={wbox, fill=green!10},
  wharn/.style={wbox, fill=blue!7},
  wgate/.style={draw, diamond, aspect=2.2, align=center, font=\scriptsize,
                inner sep=1pt, fill=orange!10},
  warr/.style={-{Latex[length=1.8mm]}, semithick},
  lane/.style={draw=gray!50, dashed, rounded corners=3pt, inner sep=2.5mm},
}

\title{\bench{}: Evaluating Data Modeling and Full-Stack Application
Generation from Natural Language}

\author{Brent Friedman\corr, Abhiram Chundru, Arya Forutanpour, Yifan Wang\corr}
\affiliations{AfterQuery}
\corrnote{Corresponding authors: \texttt{brent@afterquery.com}, \texttt{yifan@afterquery.com}}

\begin{document}

\maketitle

\begin{abstract}
Coding agents can now build database-backed applications from written specifications. Existing benchmarks, however, grade either user-visible workflows or schema resemblance to a reference, leaving business logic and data integrity untested. We present \bench{}, a benchmark for data modeling and full-stack application generation from natural language. Given a business brief and an engineering contract, an agent must build a bootable Node/Express application on PostgreSQL whose backend implements the required workflows and whose database enforces the stated rules. Grading is deterministic, uses no LLM judge, and runs in three tiers covering database integrity, backend business logic, and interface wiring. Across 89 tasks with five attempts each, pass rates range from 33.5\% (DeepSeek V4 Pro) to 67.6\% (Claude Opus 4.8). Every model passes the database tier on 87--96\% of attempts and the top three pass the interface tier on 89--93\%. The separation of model performance comes from the backend tier, where pass rates range from 51\% to 74\%. The dominant backend failure is over-strictness. Every model rejects valid writes more often than it accepts invalid ones (2--9\% against 1--3\% of write probes), most often by enforcing a constraint the contract does not state. We release nine tasks with the grader, agent harness, and every graded attempt publicly, and hold out eighty as a private evaluation set.
\end{abstract}

\section{Introduction}\label{sec:intro}

Today's enterprise software relies on relational databases to represent business operations and enforce their rules. Data modeling translates these rules into invariants that must hold whenever records are created, updated, or deleted: referential integrity, temporal validity, immutability after sign-off, and the distinction between stored and derived values. Errors in this data layer are hard to detect and propagate silently. One practitioner's review of 40 production databases found that three quarters declared no foreign-key constraints \citep{kononow2018fk}, and critical constraints are often implicit in a specification. An application may complete expected workflows while accepting writes that leave the database invalid, with corruption surfacing only later as production failures \citep{liu2024dbbugs}.

Large language model (LLM) coding agents increasingly implement application data layers, but current benchmarks rarely test whether their implementations preserve the invariants implied by a specification. Software-engineering benchmarks score code patches against hidden tests \citep{jimenez2024swebench,chowdhury2024verified} or evaluate tool use \citep{merrill2026terminalbench,yao2024taubench}. End-to-end application benchmarks evaluate observable behavior but generally do not test whether the underlying database enforces the required invariants \citep{zhong2026vibench,vcb2026}. Schema-generation benchmarks inspect the database more directly, but typically compare generated schemas with a single reference using string or set overlap \citep{wang2025schemaagent,zheng2026dblifebench}, penalizing behaviorally correct alternatives while rewarding superficially similar schemas that fail to enforce the intended rules.

\bench{} evaluates whether a running application faithfully implements the data requirements in its specification. Given a business brief and a binding engineering contract, an agent must deliver a bootable Node/Express application backed by PostgreSQL and accessible through a staff interface. The grading workload stays hidden from the agent: it reaches the sandbox only after the build ends and is withheld from release, which limits reward hacking through hardcoded or memorized values.

This work makes three contributions. (i)~To our knowledge, \bench{} is the first benchmark to grade the data model of a running, agent-built application rather than a schema in isolation or a user-visible workflow: a manifest-based protocol lets correct designs pass without a reference schema (Appendix~\ref{app:signatures} lists the known exceptions), and a three-tier harness tests database integrity, HTTP behavior, and interface wiring with no LLM judge. (ii)~An 89-task benchmark spanning distinct business domains, every task validated against a control trio, split into a nine-task public set, released with the agent harness and every graded attempt on it, and an eighty-task private set with a family-held-out evaluation protocol. (iii)~A taxonomy of recurring data-modeling failures in frontier coding agents whose central finding, that every model errs far more often by rejecting valid input than by accepting invalid input, runs opposite to the missing-check failures reported for generated code.

\section{Related Work}\label{sec:related}

\textbf{Software agent benchmarks.}
SWE-bench and its Verified subset \citep{jimenez2024swebench,chowdhury2024verified} grade repository patches with hidden tests, Terminal-Bench \citep{merrill2026terminalbench} scores terminal tasks with environment-specific suites, and $\tau$-bench \citep{yao2024taubench} compares the final database state of a tool-using agent with an annotated goal. All grade outcomes deterministically, but none examines the design or enforcement of the application's data model.

\textbf{End-to-end application benchmarks.}
ViBench \citep{zhong2026vibench}, Vibe Code Bench \citep{vcb2026}, WebCoderBench \citep{webcoderbench2026}, and VISTA \citep{vista2026} ask agents to build complete web applications and grade them through browser-driven workflows, LLM-based evaluators, or DOM and visual similarity. BaxBench \citep{vero2025baxbench} generates backends from an API specification and grades them with functional tests and end-to-end security exploits over HTTP; FullStack Bench \citep{fullstackbench2024} scores single-function code with unit tests. These are the closest antecedents to our setting, but they grade observable pages and workflows, often with evaluators that add judge-dependent variance \citep{li2024llmjudge,gu2024judgesurvey}, and they cannot tell a persisted value from a hardcoded or stale one, or a database-enforced invariant from an application-level check.

\textbf{Database and schema benchmarks.}
\emph{Schema-as-input} benchmarks supply the database structure and score a task over it (text-to-SQL \citep{yu2018spider,li2023bird,lei2025spider2}, constraint-derived question answering \citep{oh2024erbench}, schema matching \citep{parciak2024schema}, data-product construction \citep{chowdhury2025dpbench}), so they do not test schema design. \emph{Schema-as-output} benchmarks score a generated schema against a reference: SchemaAgent \citep{wang2025schemaagent} and LLM database-design tools \citep{divljan2025llm} compare tables, attributes, keys, and types; DBLifeBench \citep{zheng2026dblifebench} scores entity names, types, and foreign keys; and DNBENCH \citep{koh2026dnbench} checks normalized decompositions from 1NF to BCNF. These treat the schema as a standalone artifact rather than as the persistence layer of a running application, and reference similarity is neither necessary nor sufficient for correctness. Appendix~\ref{app:related-table} compares all of these benchmarks along the dimensions above.

\section{The \bench{} Benchmark}\label{sec:bench}

\subsection{Problem Formulation}\label{sec:formulation}

\begin{figure}[t]
\centering
{\aqtimes
\begin{tikzpicture}[x=1mm,y=1mm, font=\scriptsize, every node/.style={outer sep=0pt}]
\useasboundingbox (0,0) rectangle (140,53);
\node[fpanel] at (0,50.6) {(a)\; Evaluation framework for an end-to-end application and its data model};

\draw[fsoft] (0,30) rectangle (23.5,47);
\pic at (1.5,34.5) {doc};
\node[anchor=north west, align=left, inner sep=0pt, text width=14.6mm] at (8.4,46) {\fh{Brief $B$}\\[0.5pt]\fs{operator voice:}\\[-1pt]\fq{``the same owner number never gets entered twice''}};
\draw[fsoft] (0,9) rectangle (23.5,26);
\pic at (1.5,13.5) {doc};
\node[anchor=north west, align=left, inner sep=0pt, text width=14.6mm] at (8.4,25) {\fh{Contract $C$}\\[0.5pt]\fs{binding spec:}\\[-1pt]\fmm{POST /owners}\\[-2pt]\fmm{GET /netting}\\[-1.5pt]\fs{wire formats, manifest}};

\pic at (32,32.5) {robot};
\node[anchor=north, align=center, inner sep=0pt] at (32,26.6) {\fh{Agent}\\[-1pt]\fs{200 steps,}\\[-2pt]\fs{4 h}};
\draw[farr] (23.5,38.5) -- (26,38.5) -- (26,32.5) -- (28.2,32.5);
\draw[farr] (23.5,17.5) -- (26,17.5) -- (26,32.5);
\draw[farrs] (35.8,32.5) -- (44,32.5) node[midway, above=1mm, flab] {ships};

\draw[fcont] (44,1) rectangle (82,49);
\node[font=\scriptsize\bfseries, text=fink, anchor=north] at (63,48.2) {Built application $A$};
\draw[fbox] (46,32) rectangle (80,44);
\pic at (47.6,34.2) {browser};
\node[anchor=north west, align=left, inner sep=0pt, text width=18.5mm] at (60.8,42.6) {\fh{Staff interface}\\[0.5pt]\fs{forms and read panels; rendered rows}};
\draw[fbox] (46,19) rectangle (80,31);
\node[anchor=north west, align=left, inner sep=0pt, text width=15mm] at (47.6,29.7) {\fmx{POST /owners}\\[-1.5pt]\fmx{POST /terms}\\[-1.5pt]\fmx{POST /invoices}\\[-1.5pt]\fmx{GET\ \ /netting}};
\node[anchor=north west, align=left, inner sep=0pt, text width=16.5mm] at (62.8,29.6) {\fh{HTTP routes}\\[0.5pt]\fs{argument names and wire formats}};
\draw[fbox] (46,7.4) rectangle (80,18);
\pic at (52.6,12.7) {db};
\node[anchor=north west, align=left, inner sep=0pt, text width=18.5mm] at (60.8,16.8) {\fh{PostgreSQL}\\[0.5pt]\fs{tables, keys, and constraints}};
\draw[farr] (63,32) -- (63,31); \draw[farr] (63,19) -- (63,18);
\node[fbox, rounded corners=1.1mm, minimum width=31mm, minimum height=5.6mm, inner sep=0.8pt] (MAN) at (63,3.8) {\fmm{GET /manifest}\\[-2pt]\fs{declares routes, selectors, db block}};

\draw[fcontw] (86,1) rectangle (124.5,49);
\node[font=\scriptsize\bfseries, text=fink, anchor=north] at (105.25,48.2) {Deterministic grader};
\foreach \t/\col/\yc/\name/\desc/\chiptext in {
  C/tierC/38/interface/{do the declared panels show the backend's rows?}/{panel rows = backend rows},
  B/tierB/25/HTTP/{seeded gold workloads replayed over the declared routes}/{GET /netting = gold value},
  A/tierA/12.7/database/{raw SQL bypasses the app; the database must refuse}/{duplicate INSERT refused}}
{
  \node[fcirc, fill=\col] (T\t) at (89.6,\yc) {\t};
  \draw[farrs] (T\t.west) -- (80,\yc);
  \node[anchor=north west, align=left, inner sep=0pt, text width=30mm] at (92.8,\yc+5.2) {\fh{Tier \t\; \name}\\[0pt]\fs{\desc}};
  \node[anchor=north west, draw=fline, fill=fground, rounded corners=0.8pt, inner sep=1.3pt, line width=0.3pt] at (92.8,\yc-2.2) {\fmx{\chiptext}\;\cok};
}
\node[fsoft, rounded corners=1.1mm, minimum width=31mm, minimum height=5.6mm, inner sep=0.8pt] (GW) at (105.25,3.8) {\fs{gold $G$, seeded workloads $W$}\\[-2pt]\fs{hidden from the agent}};
\draw[farr, dashed] (MAN.east) -- (GW.west) node[midway, above=0.8mm, flab] {binds};

\draw[farrs] (124.5,31) -- (127.5,31);
\node[anchor=south west, inner sep=0pt] at (127.5,43.4) {\fh{Verdict}};
\draw[fline, line width=0.4pt] (127.5,43) -- (140,43);
\node[flab, anchor=south] at (130.3,39.7) {$\mathcal{A}$};
\node[flab, anchor=south] at (132.7,39.7) {$\mathcal{B}$};
\node[flab, anchor=south] at (135.1,39.7) {$\mathcal{C}$};
\node[flab, anchor=south, font=\fontsize{5}{5}\selectfont] at (138.3,39.8) {pass};
\draw[fline, line width=0.3pt] (127.5,39.3) -- (140,39.3);
\draw[fline, line width=0.3pt, dashed] (136.7,39.3) -- (136.7,23.3);
\foreach \r/\y/\a/\b/\c/\p in {1/37/\cok/\cbad/\cok/\cbad, 2/34/\cok/\cok/\cok/\cok, 3/31/\cok/\cbad/\cbad/\cbad, $\cdots$/28/$\cdots$/$\cdots$/$\cdots$/$\cdots$, 5/25/\cok/\cok/\cok/\cok}{
  \node[flab, anchor=center] at (127.9,\y) {\r};
  \node[anchor=center, inner sep=0pt] at (130.3,\y) {\a};
  \node[anchor=center, inner sep=0pt] at (132.7,\y) {\b};
  \node[anchor=center, inner sep=0pt] at (135.1,\y) {\c};
  \node[anchor=center, inner sep=0pt] at (138.3,\y) {\p};
}
\draw[fline, line width=0.4pt] (127.5,23.3) -- (140,23.3);
\node[anchor=north west, align=left, inner sep=0pt, text width=12.5mm] at (127.5,22) {\fs{five attempts per task; pass $=\mathcal{A}\wedge\mathcal{B}\wedge\mathcal{C}$; no language model in scoring}};
\end{tikzpicture}

\vspace{1.5mm}
\begin{tikzpicture}[x=1mm,y=1mm, font=\scriptsize, every node/.style={outer sep=0pt}]
\useasboundingbox (0,0) rectangle (140,49);
\node[fpanel] at (0,46.6) {(b)\; One task: hard constraints versus soft design choices, \code{royalty\_netting}};
\node[flab, anchor=south west] at (0,43.4) {Hard constraints the brief states, each backed by a probe (graded)};
\node[flab, anchor=south west] at (106,43.4) {Soft design choices (not graded)};

\foreach \x/\q/\h/\p/\icon in {
  0/{``the same owner number never gets entered twice \ldots\ no reference can collide''}/{Owner number and reference are identity keys}/{Tier A: raw-SQL duplicate insert, which the database itself must refuse}/key,
  35/{``Absent means not borne, plain and simple.''}/{A missing term means not borne; the net sums borne categories only}/{Tier B: read with a term missing; gold returns zero, not no row}/empty,
  70/{``figure this fresh off the current pool \ldots\ the latest correction on file counts''}/{Net is re-derived on every read; the latest correction governs}/{Tier B: re-read after a term change and two corrections; Tier A: no stored net column}/redo}
{
  \draw[fbox] (\x,18.5) rectangle (\x+33,42.5);
  \fill[hardc, rounded corners=0.6pt] (\x,18.5) rectangle (\x+1,42.5);
  \pic at (\x+27.6,40) {\icon};
  \node[anchor=north west, align=left, inner sep=0pt, text width=24.5mm] at (\x+2.2,41.4) {\fq{\q}};
  \node[anchor=north west, align=left, inner sep=0pt, text width=30.5mm] at (\x+2.2,32.6) {{\fh{\h}}\\[1.5pt]\fs{\p}};
}
\draw[fsoft] (106,30.2) rectangle (140,42.5);
\fill[softc, rounded corners=0.6pt] (106,30.2) rectangle (107,42.5);
\pic at (129.6,34.6) {tables};
\node[anchor=north west, align=left, inner sep=0pt, text width=21mm] at (108.2,41.4) {\fh{Table shape}\\[1pt]\fs{one references table or a trigger; terms in one table or split}};
\draw[fsoft] (106,18.5) rectangle (140,28.8);
\fill[softc, rounded corners=0.6pt] (106,18.5) rectangle (107,28.8);
\node[anchor=north west, align=left, inner sep=0pt, text width=31mm] at (108.2,27.7) {\fh{Naming and indexes}\\[1pt]\fs{never compared to the gold design}};

\node[flab, anchor=south west] at (0,15.3) {Contract boundary: a losing attempt rejects a write the contract allows};
\node[flab, anchor=base west] at (0,12.8) {workload $W$ sends};
\node[flab, anchor=base west] at (37,12.8) {application $A$ answers};
\node[flab, anchor=base west] at (77,12.8) {gold $G$ answers};
\node[flab, anchor=base west] at (107,12.8) {verdict};
\draw[fsoft] (0,0.5) rectangle (33,12.0);
\node[anchor=north west, align=left, inner sep=0pt, text width=31mm] at (1.2,11.1) {\fmm{set\_lease\_term}\\[-1.5pt]\fmm{\{..., bears: false\}}\\[1pt]\fs{a valid term: this owner does not bear the category}};
\draw[farrs] (33.3,6.5) -- (36.7,6.5);
\draw[fbox] (37,0.5) rectangle (73,12.0);
\fill[hardc, rounded corners=0.6pt] (37,0.5) rectangle (38,12.0);
\node[anchor=north west, align=left, inner sep=0pt, text width=33mm] at (39.2,11.1) {\fmm{409 "... and bears are all}\\[-1.5pt]\fmm{required."}\\[1pt]\fs{a presence check that reads false as missing}};
\node[flab, anchor=center] at (75,6.5) {$\neq$};
\draw[fbox] (77,0.5) rectangle (103,12.0);
\fill[softc, rounded corners=0.6pt] (77,0.5) rectangle (78,12.0);
\node[anchor=north west, align=left, inner sep=0pt, text width=23mm] at (79.2,11.1) {\fmm{2xx \{ok: true\}}\\[1pt]\fs{the write the workload expected to succeed}};
\draw[farrs] (103.3,6.5) -- (106.7,6.5);
\draw[fsoft] (107,0.5) rectangle (140,12.0);
\node[anchor=north west, align=left, inner sep=0pt, text width=31mm] at (108.2,11.1) {\fh{Tier B \cbad\; attempt fails}\\[1pt]\fs{7 of 15 losing attempts refuse a valid term write}};
\end{tikzpicture}}
\caption{\textbf{Evaluating an agent-built application and its data model.} (a) The agent receives a brief $B$ and a contract $C$ and ships an application $A$; the grader binds to $A$'s manifest and verifies it from outside at three surfaces, and an attempt passes only if all three tiers pass (verdict checklist schematic). (b) \code{royalty\_netting}: three sentences of the brief become three probed hard constraints, while table shape and naming stay soft design choices the grader never inspects, and the trace shows an attempt failing Tier~B by refusing a valid write.}
\label{fig:overview}
\end{figure}
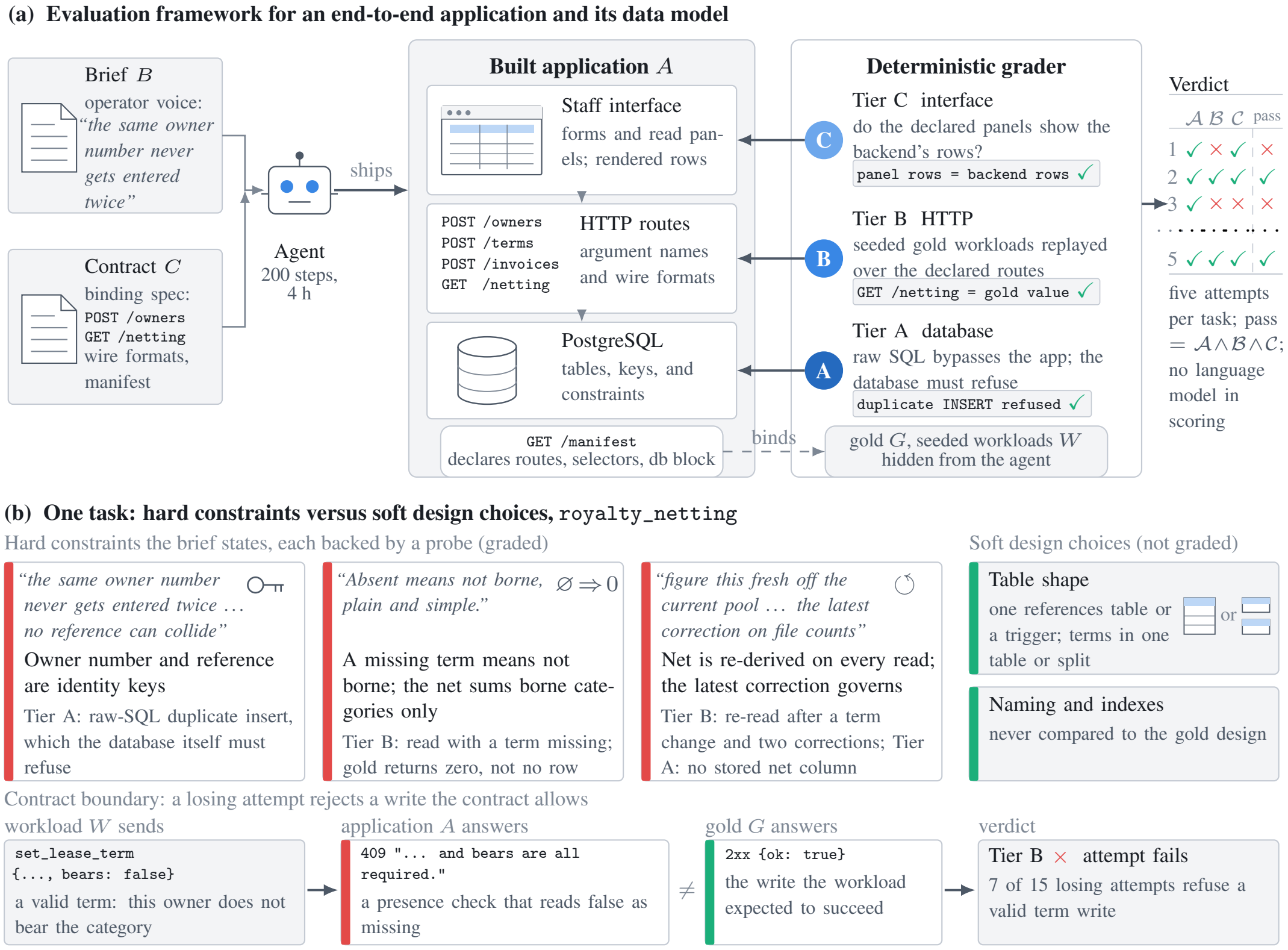

\textbf{Task.}
A task is a tuple $T = (B, C, G, W)$. The business brief $B$ is an operator-voice narrative of how the business runs and the agent's only source of domain rules. The engineering contract $C$ is the binding specification the agent builds to: platform, logical operations with their argument and return names, the request/response envelope, self-declaration format, authentication, and the public site. The gold implementation $G$ is a hidden reference build, and the workload generator $W$ produces the task's gold workload from a fixed seed. The agent sees only $(B, C)$ in a sandbox with PostgreSQL and a runtime and must produce an application $A$ that boots via \code{run.sh} (Figure~\ref{fig:overview}a); $G$, $W$, the workload, and every probe stay with the grader, and the workload reaches the sandbox only after the build ends, so the agent never sees an expected output. Appendix~\ref{app:terms} lists all notation and terminology used in this work.

\textbf{Graded properties.}
An \emph{invariant} is a rule about the data that must hold whichever code path wrote it: an owner number is entered once, a signed figure never changes, a net is derived rather than stored. A \emph{hard constraint} is an invariant the brief states or directly implies, and every one is backed by a deterministic probe (red cards in Figure~\ref{fig:overview}b). They come in two kinds, and every task carries both: workflow rules (which correction governs, what an absent record means, how a figure is derived, what must be refused) and integrity rules (identity keys, references, immutability). A \emph{soft design choice} is anything the contract leaves open, such as table shape, naming, and indexing (the green cards); it is never graded directly, and a choice that behaves correctly passes, apart from the probe limits documented in Appendix~\ref{app:signatures}. Two soft-looking choices are graded anyway, because both are behavioral hazards a deterministic probe can catch: storing a derivable fact redundantly, and entity--attribute--value over-sharing (\S\ref{sec:harness}). The benchmark therefore measures whether a model (a)~implements every hard constraint of both kinds and (b)~refrains from inventing hard constraints the contract does not state; the trace at the bottom of Figure~\ref{fig:overview}b shows an attempt failing on (b).

\textbf{Self-declaration.}
The contract requires $A$ to publish a manifest $M(A) = (R, \Sigma, D)$ at \code{GET /manifest}. $R$ lists the HTTP routes the application exposes and the argument names each accepts; $\Sigma$ names the interface panels the grader may inspect; and the \code{db} block $D$ points to the tables and columns that hold protected values (frozen figures and unique keys), so Tier~A knows where to probe. The grader discovers everything it probes from $M(A)$, so nothing about the gold design enters grading.

\textbf{Pass criterion.}
Grading is a deterministic predicate over three independent surfaces,
\begin{equation}
\mathrm{pass}(A) \;=\; \underbrace{\mathcal{A}(A)}_{\text{database}} \;\wedge\; \underbrace{\mathcal{B}(A)}_{\text{HTTP}} \;\wedge\; \underbrace{\mathcal{C}(A)}_{\text{interface}},
\label{eq:verdict}
\end{equation}
with the tiers defined in \S\ref{sec:harness}.

\textbf{Metrics.}
Every task is attempted five times. The headline \emph{pass rate} is the fraction of a task's attempts that pass, averaged over tasks so every task weighs equally, with a bootstrap interval over tasks (10{,}000 resamples, 95\% percentile). \emph{pass@5}, the fraction of tasks solved at least once \citep{chen2021codex}, measures the ceiling with retries, and the \emph{per-tier pass rate} says which surface moved. A task's \emph{pass count} $c \in \{0,\dots,5\}$ is its number of passing attempts, and its \emph{band}, never ($c=0$), sometimes ($1 \le c \le 4$), or always ($c=5$) solved, separates tasks that discriminate between models from those that do not. Two \emph{direction diagnostics}, over-permissive probe failures (a write accepted where gold rejects) and over-strict ones (a write rejected where gold accepts), counted once per workflow at its first failure, expose the mechanism of failure; we report their ratio and the false-refusal and false-accept rates over every write probe (\S\ref{sec:signatures}). Appendix~\ref{app:headline} tabulates every metric with its interval.

\subsection{Grading Harness}\label{sec:harness}

The harness composes standard testing ideas, behavioral checks in the tradition of metamorphic, property-based, and differential testing \citep{chen2018metamorphic,claessen2000quickcheck,mckeeman1998differential}, execution grading \citep{chen2021codex}, hidden test workloads, and taint-style value provenance \citep{schwartz2010taint}, and applies them jointly to the data layer of a running application.

\textbf{Tier A: database enforcement.}
An integrity rule enforced only in application code is no integrity rule, since any concurrent writer, migration script, or bug that touches the database directly can violate it. Tier~A therefore connects to PostgreSQL and attempts violations with raw data-manipulation-language (DML) statements, inserting a duplicate under a declared identity key, mutating a signed record, orphaning a child row, and passes only if the database itself refuses. The structure scan seeds distinctive values through the application's own write path and searches the physical schema for unexplained copies (a value-provenance dye), which finds redundant storage of derivable facts from where the dye lands rather than from table or column names (Appendix~\ref{app:limitations} notes one task where column naming still mattered).

\textbf{Tier B: business logic over HTTP.}
The grader runs the hidden gold implementation on the seeded workload to obtain expected outputs, replays the same workload against the submission over its declared routes, and passes it when the results match: values compared exactly under the canonicalization the contract discloses (\S\ref{sec:validity}), money at cent precision and rates at full precision. Gold variants exist only at authoring time, to certify that a task admits more than one design; the grader never matches a submission against them. Replay covers happy-path, rejection, and anomaly workloads, so the tier catches wrong derived values, wrong accept-or-reject decisions, stale caches, and self-invented input validation.

\textbf{Tier C: interface wiring.}
The interface tier asks one question: is this panel connected to the backend? Each backend row must claim a distinct rendered row through per-row anchor evidence, distinctive values from the backend's actual response, tolerant of rendering choices such as thousands separators, currency symbols, date formats, nulls shown as dashes, labeled enums, or extra columns; weak evidence (argument echoes, values shared by every row, bare single digits, hidden-node text) does not count. Row-count and fabrication checks and a check that rejected writes surface a refusal complete the tier. Exact value verification is Tier~B's job, where no rendering layer intervenes; this tier catches hardcoded panels, unwired reads, and silent success on a rejected write.

\textbf{Anti-gaming spine.}
The answer key never enters the build workspace; the sandbox has no grader access; Tier~A cannot be satisfied by application code; the structure scan blocks the giant-denormalized-table strategy that would otherwise satisfy Tier~B; and Tier~C's evidence tiers resist echo-stuffing.

\subsection{Benchmark Construction}\label{sec:dataset}

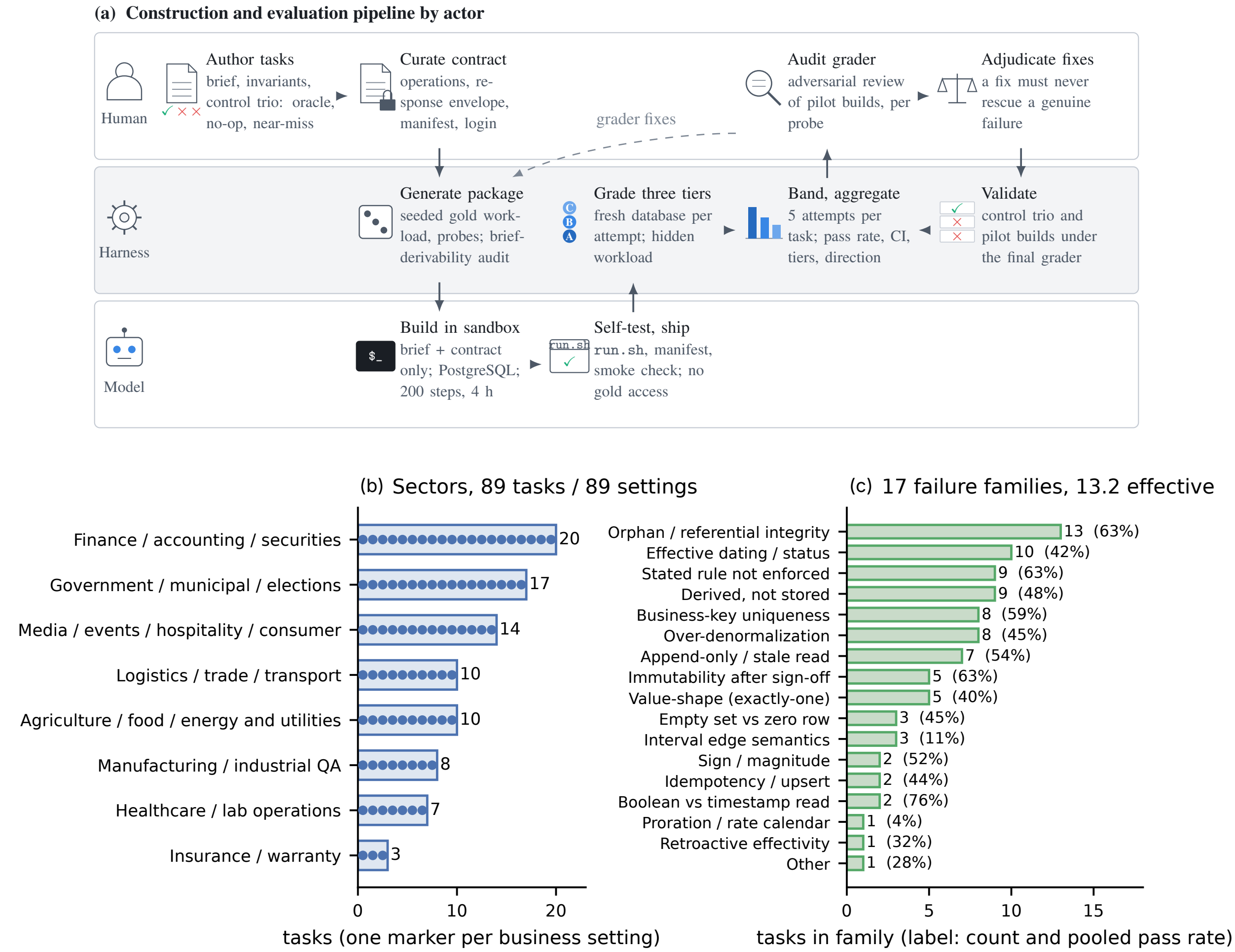
\begin{figure}[t]
\centering
{\aqtimes\begin{tikzpicture}[x=1mm,y=1mm, font=\scriptsize, every node/.style={outer sep=0pt}]
\useasboundingbox (0,1) rectangle (140,59);
\node[fpanel] at (0,56.4) {(a)\; Construction and evaluation pipeline by actor};
\foreach \y/\name/\icon/\fillc in {38/Human/person/white, 20/Harness/gear/fground, 2/Model/robotsm/white}{
  \draw[draw=fline, fill=\fillc, rounded corners=2pt, line width=0.4pt] (0,\y) rectangle (140,\y+17);
  \pic at (4,\y+10.2) {\icon};
  \node[anchor=north, inner sep=0pt] at (4,\y+6.2) {\fs{\name}};
}
\newcommand{\pcell}[5]{
  \node[anchor=north west, align=left, inner sep=0pt, text width=17mm] (pc) at (#1+7,#2+14.3) {\fh{#4}\\[0.3pt]\fs{#5}};
  \path (pc.south) ++(0,-1.2) coordinate (pcb);
  \path (#1+24.5,#2) coordinate (pcr);
  \begin{scope}[on background layer]
    \draw[fbox] (#1,#2+15.5) rectangle (pcb -| pcr);
  \end{scope}
  \pic at (#1+3.7,#2+9.6) {#3};
}
\pcell{8}{38}{doctrio}{Author tasks}{brief, invariants, control trio: oracle, no-op, near-miss}
\pcell{34}{38}{doclock}{Curate contract}{operations, response envelope, manifest, login}
\pcell{86}{38}{magnifier}{Audit grader}{adversarial review of pilot builds, per probe}
\pcell{112}{38}{scale}{Adjudicate fixes}{a fix must never rescue a genuine failure}
\pcell{34}{20}{dice}{Generate package}{seeded gold workload, probes; brief-derivability audit}
\pcell{60}{20}{tiers}{Grade three tiers}{fresh database per attempt; hidden workload}
\pcell{86}{20}{bars}{Band, aggregate}{5 attempts per task; pass rate, CI, tiers, direction}
\pcell{112}{20}{trio}{Validate}{control trio and pilot builds under the final grader}
\pcell{34}{2}{terminal}{Build in sandbox}{brief + contract only; PostgreSQL; 200 steps, 4 h}
\pcell{60}{2}{ship}{Self-test, ship}{\code{run.sh}, manifest, smoke check; no gold access}
\draw[farrs] (32.5,46.5) -- (34,46.5);        
\draw[farrs] (46.25,39.5) -- (46.25,35.5);    
\draw[farrs] (46.25,21.5) -- (46.25,17.5);    
\draw[farrs] (58.5,10.5) -- (60,10.5);        
\draw[farrs] (72.25,17.5) -- (72.25,21.5);    
\draw[farrs] (84.5,28.5) -- (86,28.5);        
\draw[farrs] (98.25,35.5) -- (98.25,39.5);    
\draw[farrs] (110.5,46.5) -- (112,46.5);      
\draw[farrs] (124.25,39.5) -- (124.25,35.5);  
\draw[farrs] (112,28.5) -- (110.5,28.5);      
\draw[farr, dashed] (86,41.5) .. controls (78,41.5) and (64,39.5) .. (56,35.6) node[pos=0.45, above=1.6mm, flab, fill=white, inner sep=1pt] {grader fixes};
\end{tikzpicture}}\\[3mm]
\begin{tikzpicture}
\node[anchor=south west, inner sep=0pt] (img) at (0,0) {\includegraphics[width=\textwidth]{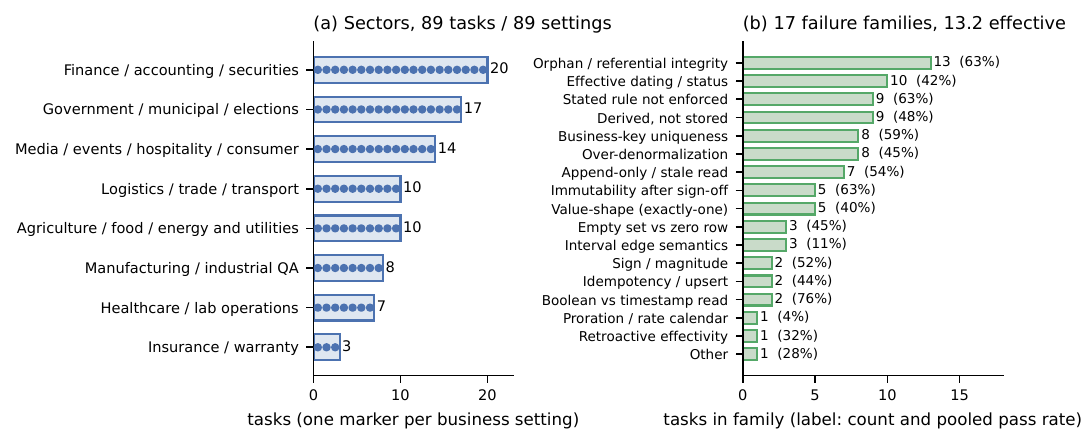}};
\begin{scope}[x={(img.south east)}, y={(img.north west)}]
  \fill[white] (0.286,0.918) rectangle (0.317,0.978);
  \fill[white] (0.683,0.918) rectangle (0.714,0.978);
  \node[inner sep=0pt, font=\sffamily\fontsize{7}{7}\selectfont] at (0.3015,0.948) {(b)};
  \node[inner sep=0pt, font=\sffamily\fontsize{7}{7}\selectfont] at (0.6985,0.948) {(c)};
\end{scope}
\end{tikzpicture}
\caption{\textbf{Construction pipeline and corpus.} (a) Pipeline by actor: humans author tasks and audit the grader, the harness generates packages and grades, and the model builds from the brief and contract alone; audit findings feed fixes back into generation and grading (\S\ref{sec:validity}). (b) Number of tasks per sector, one marker per task (every task is a different business setting). (c) The 17 failure families: each task is written to catch one specific data-modeling mistake, grouped into families. Bar: number of tasks targeting the family. Percentage: pass rate on that family's tasks, all five models pooled; lower means harder.}
\label{fig:dag}
\end{figure}

Figure~\ref{fig:dag} shows the pipeline by actor: humans author and curate tasks (brief, contract, control trio, and probes), adversarially audit the grader (\S\ref{sec:validity}), and adjudicate fixes. The benchmark contains 89 tasks (a ninetieth was retired in quality assurance), each validated against a control trio: a hidden oracle implementation and its alternative designs must pass, and an empty no-op submission and at least three adversarial near-miss implementations must fail, so every task's probes are checked against known-good and known-bad designs.

\textbf{Corpus.}
Each task package ships the brief and contract, the deterministic grader, the seeded gold workload generator, and per-attempt grade records and build trajectories for the five reference models. The 89 tasks span 89 distinct business settings across eight sectors (Figure~\ref{fig:dag}b; Appendix~\ref{app:domains}), so schema vocabulary cannot be pattern-matched from one task to the next. Skill breadth is measured separately: each task elicits one of 17 failure families (Figure~\ref{fig:dag}c; Appendix~\ref{app:families}), with an effective diversity (perplexity of the family distribution) of 13.2 families. Roughly two thirds are workflow rules (effective dating, derived-versus-stored values, corrections and stale reads, empty-set-versus-zero-row contracts, interval edges, sign conventions, proration) and one third database-hygiene rules (referential integrity, business-key uniqueness, immutability after sign-off, over-denormalization). Pooled over the five models, family pass rates range from 76\% on the boolean-versus-timestamp read contract to 4\% on proration (one task); among families with at least five tasks, from 63\% (immutability after sign-off) to 40\% (the exactly-one value-shape contract).

\textbf{Example task.}
The \code{royalty\_netting} brief describes netting post-production costs out of royalty payments (Appendix~\ref{app:example} gives its operative paragraphs and full probe set). Figure~\ref{fig:overview}b traces it through the harness: three brief sentences become three hard constraints, each with a Tier~A or Tier~B probe, while table shape is left to the agent. Its workflow rules have sharp edges: ``the latest correction on file is the one that counts'' makes the pool total a function of the correction history rather than the invoice table, and ``absent means not borne'' is an empty-set-versus-zero contract that an inner join silently violates. Of its 15 losing attempts, eight return a wrong figure on a read and seven refuse a valid term write (Appendix~\ref{app:example}).

\textbf{Public/private partition.}
Nine tasks form the public set, released with the evaluation code, and eighty are held out as a family-stratified private set to limit contamination; all numbers here use all 89, and Appendix~\ref{app:partition} lists the released artifacts and the family-held-out splits.

\section{Experiments}\label{sec:experiments}

\subsection{Evaluation setup}\label{sec:setup}

\textbf{Models.}
We evaluate five models spanning the frontier and the open-weight tier: Claude Opus 4.8, Kimi K3, GPT-5.6 Sol (Responses API), DeepSeek V4 Pro, and Qwen3.8-Max. Opus (maximum), Sol (effort max), and Kimi and DeepSeek (effort high) run at the highest reasoning setting their APIs expose through the harness. Qwen3.8-Max is the exception: it takes a thinking-token budget, which we cap at 4{,}000 tokens per turn, far below the API default of the model maximum, under which a pilot turn took 8--17 minutes. The cap binds on a fifth of its turns, so Qwen is evaluated below its highest reasoning setting (Appendix~\ref{app:config}).

\textbf{Harness and protocol.}
All models are driven by the OpenHands coding agent \citep{wang2025openhands} (OpenHands CLI 0.62.0, native function calling) with a fixed budget of 200 steps and a 4-hour wall-clock cap per attempt (Appendix~\ref{app:config}). Every task receives five fresh builds per model, each in an ephemeral sandbox, graded on a fresh database against the same hidden workload, which is copied into the sandbox only after the build ends; an attempt ended by an infrastructure fault is re-run (Appendix~\ref{app:config}).

\subsection{Results}\label{sec:results}

\begin{figure}[t]
\centering
\includegraphics[width=\textwidth]{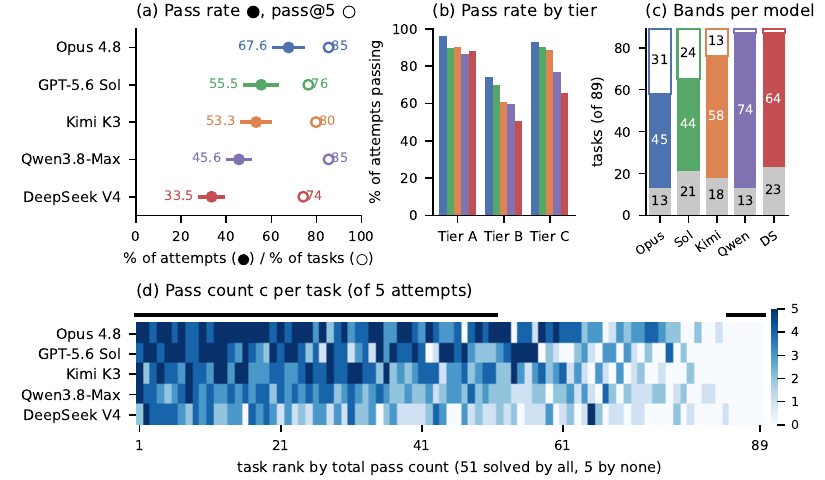}
\caption{\textbf{Evaluation results on frontier models.} 89 tasks, five attempts each. (a) Pass rate with a 95\% bootstrap confidence interval over tasks (filled) and pass@5, the fraction of tasks solved at least once (open). (b) Fraction of graded attempts passing each tier; Tier~B separates the models. (c) Band distribution per model: never solved (grey), in-band (color), always solved (white). (d) Pass count $c$ per task and model, tasks sorted by total pass count; black bars mark the 51 tasks solved at least once by every model and the 5 solved by none.}
\label{fig:results}
\end{figure}

Figure~\ref{fig:results} reports the headline comparison; Appendix~\ref{app:headline} tabulates it. Claude Opus~4.8, run at maximum reasoning effort, leads with a 67.6\% pass rate (95\% CI $[60.2, 74.8]$), followed by GPT-5.6~Sol at 55.5\% $[47.4, 63.4]$, Kimi~K3 at 53.3\% $[46.1, 60.4]$, Qwen3.8-Max at 45.6\% $[39.8, 51.2]$, and DeepSeek~V4~Pro at 33.5\% $[27.6, 39.3]$. Paired over tasks, Opus leads Sol by 12.1 points (95\% CI $[3.6, 20.4]$), Kimi leads Qwen by 7.6 $[1.6, 13.5]$, and Qwen leads DeepSeek by 12.1 $[5.6, 18.7]$, while Sol and Kimi ($+2.2$, $[-5.4, 9.9]$) are statistically tied. Retries change the ordering: Qwen solves 76 tasks at least once, as many as Opus, and more than Kimi (71) or Sol (68), so the middle of the table separates on reliability rather than on the size of the solvable set (pass\textsuperscript{\^{}}5: Sol 27\%, Kimi 15\%, Qwen 2\%).

\textbf{Per-tier decomposition.}
The per-tier decomposition (Figure~\ref{fig:results}b) places nearly all of the separation in Tier~B, the business-logic tier. Tier~A passes on 87--96\% of attempts for every model and Tier~C on 89--93\% for the top three, while Tier~B ranges from 74\% (Opus) down to 51\% (DeepSeek). DeepSeek has a second bottleneck in the interface, passing Tier~C on only 65\% of attempts (Qwen 77\%).

\textbf{Bands and the task set.}
For every model, at least 44 of 89 tasks are in-band ($1 \le c \le 4$), the region that carries discriminative signal; ten tasks are in-band for all five models. Fifty-one tasks are solved at least once by every model and five by none (Figure~\ref{fig:results}d; the five are listed in Appendix~\ref{app:pertask}). The unsolved five span four failure families.

\subsection{Failure signatures}\label{sec:signatures}

\begin{figure}[t]
\centering
\includegraphics[width=\textwidth]{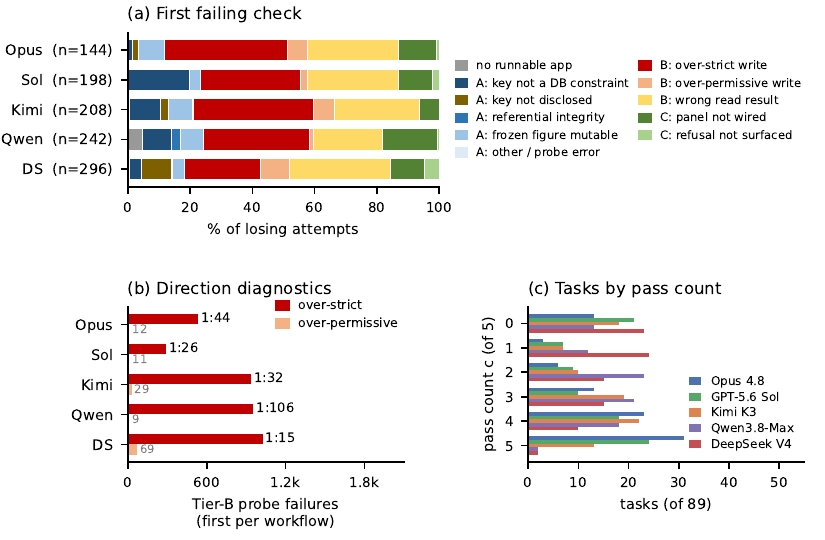}
\caption{\textbf{First-failure decomposition of losing attempts.} (a) The first failing check of every losing attempt, assigned deterministically from the grade record in tier order (no runnable application; then Tier~A, B, C), with each model's number of losing attempts in parentheses. (b) Tier-B probe failures by direction, counted once per workflow at its first failure; the label is the over-permissive\,:\,over-strict ratio. (c) Number of tasks at each pass count $c$.}
\label{fig:signatures}
\end{figure}

\textbf{Over-strictness dominates.}
Each losing attempt is assigned one category, its first failing check in tier order (no runnable application, then Tiers A, B, C), by a fixed rule over the grade record (Figure~\ref{fig:signatures}a). Rejecting a contract-valid write is the most common first failure for four of the five models (32--40\% of their losing attempts; 24\% for DeepSeek). Counted per workflow, over-strict Tier-B failures outnumber over-permissive ones by 15 to one (DeepSeek) up to 106 to one (Qwen) (Figure~\ref{fig:signatures}b). Normalized by opportunity over every Tier-B write probe, models refuse 2.0--9.2\% of the writes the gold accepts and accept only 0.7--2.9\% of the writes the gold refuses (Table~\ref{tab:direction}). Wrong read results are the second failure for those four models and the first for DeepSeek (22--32\% of losing attempts), and database-tier failures are a minority everywhere (12--23\%). Prior work on generated code reports the opposite failure, missing checks rather than extra ones \citep{li2025robustness,pearce2022asleep}; here the direction of error is reversed for every model.

\textbf{What the refusals say.}
Refusal messages fall into recurring shapes. Some reject input shape, such as whole-number checks on quantities the workload sends as fractions or a date demanded where the workload sends a timestamp. Beyond input shape, the recurring class is rule-shaped: the application invents a rule the brief never states, or extends one it states for a different operation, and enforces it as a 409 (on ticketing, a reissue refused because one coupon has already flown). Appendix~\ref{app:signatures} gives the full decomposition.

\textbf{Per-build variance and coverage.}
In-band tasks spread across pass counts one to four for every model (Figure~\ref{fig:signatures}c): the same model builds the correct data model in some attempts and ships a rejected write or a malformed query in others, and the $n{=}5$ protocol keeps this variance on purpose. Where over-strictness fires before the designed trap, the loss is a genuine backend failure but the task's data-model competency goes unmeasured for that attempt, so headline scores should be read next to Figure~\ref{fig:signatures}a; we keep input discipline graded, since a backend that rejects contract-valid input is broken.

\subsection{Cross-harness comparison}\label{sec:crossharness}

\begin{table}[t]
\caption{Cross-harness comparison on a 20-task stratified subset, five attempts per model per harness, same frozen grader. Both harnesses run a 40-minute wall; Opus rows use its default configuration without extended thinking in both. Pass rates carry 95\% bootstrap intervals; $\Delta$ is the mean per-task difference (OpenCode $-$ OpenHands) with its interval, and $\uparrow$/$\downarrow$/$=$ counts tasks where OpenCode is higher, lower, or tied.}\label{tab:harness}
\begin{center}
\scriptsize
\resizebox{\linewidth}{!}{%
\begin{tabular}{@{}l cc c c cc cc@{}}
\toprule
& \multicolumn{2}{c}{\textbf{Pass rate (95\% CI)}} & \textbf{Paired $\Delta$} & \textbf{Tasks} & \multicolumn{2}{c}{\textbf{pass@5}} & \multicolumn{2}{c}{\textbf{No runnable app}} \\
\cmidrule(lr){2-3}\cmidrule(lr){4-4}\cmidrule(lr){5-5}\cmidrule(lr){6-7}\cmidrule(lr){8-9}
\textbf{Model} & \textbf{OpenHands} & \textbf{OpenCode} & \textbf{(OC$-$OH)} & \textbf{$\uparrow$/$\downarrow$/$=$} & \textbf{OH} & \textbf{OC} & \textbf{OH} & \textbf{OC} \\
\midrule
Claude Opus 4.8      & 71 {\scriptsize[58,\,83]} & 81 {\scriptsize[68,\,92]} & $+10$ {\scriptsize[$-3$,\,$+23$]}  & 9/5/6  & 95 & 95 & 0\%  & 0\% \\
Kimi K3              & 62 {\scriptsize[50,\,74]} & 57 {\scriptsize[41,\,72]} & $-5$ {\scriptsize[$-17$,\,$+7$]}  & 8/10/2  & 95 & 80 & 0\%  & 4\% \\
GPT-5.6 Sol          & 47 {\scriptsize[29,\,65]} & 64 {\scriptsize[46,\,81]} & $\mathbf{+17}$ {\scriptsize[$+7$,\,$+28$]}  & 10/1/9 & 70 & 90 & 0\%  & 0\% \\
DeepSeek V4 Pro      & 41 {\scriptsize[28,\,54]} & 43 {\scriptsize[31,\,55]} & $+2$ {\scriptsize[$-9$,\,$+14$]} & 6/8/6  & 80 & 90 & 1\%  & 0\% \\
Qwen3.8-Max          & 33 {\scriptsize[22,\,45]} & 56 {\scriptsize[41,\,71]} & $\mathbf{+23}$ {\scriptsize[$+10$,\,$+37$]} & 13/3/4 & 70 & 90 & 28\% & 0\% \\
\bottomrule
\end{tabular}}
\end{center}
\end{table}

Because the coding-agent harness is part of the system under test (\S\ref{sec:setup}), we rebuilt all five models under a second agent, the OpenCode CLI, on a stratified random 20-task subset with the same 40-minute wall, endpoints, and frozen grader (Table~\ref{tab:harness}; Appendix~\ref{app:harness}). Opus leads under both agents, three of the five paired differences have intervals that include zero, and Sol gains $+17$ points with no build-time explanation. Below the leader the order moves: Kimi is ahead of Sol under OpenHands and behind it under OpenCode, and Qwen3.8-Max rises from last to fourth. Qwen's $+23$ is speed rather than reasoning: under OpenHands with a 40-minute wall it produced no runnable application on 28\% of these attempts, under OpenCode on none, and under the 4-hour wall of the main evaluation its OpenHands attempts pass 48\% and the paired difference falls to $+8$ $[-4, +20]$. Lower-half rankings therefore depend on the harness and the wall-clock budget together.

\section{Grader Validity: Artifact Classes and Controls}\label{sec:validity}

A hidden test cannot be argued with, yet the same machinery can manufacture difficulty unrelated to the intended skill, so we treat the grader as an object of study. Before the evaluation we ran a pilot in which every failing agent build was adversarially reviewed against the probe it failed; each round isolated an artifact class, produced a fix, and verified it with controls (Appendix~\ref{app:artifacts} gives mechanisms and fixes). Six classes emerged: \emph{rendering-layer value re-checking} (commas, null dashes, and labeled enums read as ``not wired''; fixed by the wiring-only Tier~C of \S\ref{sec:harness}); \emph{undisclosed grader dialect} (values in forms the contract never states, such as scientific notation, months sent as full dates, timestamps in Postgres text form, or enum tokens the brief words differently; fixed by value-identical normalization, disclosure, and resending a refused value in its other standard forms); \emph{brief-contradicting gold} (a workload that performs an action its own brief forbids, on seven tasks; rewritten to respect the brief, keeping each probe's tested property); \emph{clock-dependent gold} (a rule stated against ``today'' that the gold reads from the operation's date and an application from its clock, on three tasks; boundaries moved so the outcome no longer depends on the reading); \emph{comparison intolerance} (correct unrounded money failing $10^{-4}$ equality; a cent-rounding retry); and \emph{verdict bookkeeping} (a stored verdict that can disagree with the tier booleans, now the single source of truth).

\textbf{Verification discipline.}
Every fix had to keep each task's control trio intact (oracle passes; no-op and near-miss fail) and must not \emph{over-rescue}: clearing an artifact must leave the genuine failures standing. On an authentication-shape task, for example, the login fix cleared every spurious 401 in the pilot builds and rescued none of them. All attempts reported in \S\ref{sec:experiments} were graded once, under the frozen grader.

\textbf{Contract-derivability lint.}
One build-time check would pre-empt every dialect artifact: each value the grader sends or compares against must be derivable from the contract text. No such lint gated this corpus, so a dialect that no pilot build tripped over could remain; we recommend it for future tasks.

\section{Discussion}\label{sec:discussion}

\textbf{Business logic separates models.}
Neither label dominates per-task difficulty (Table~\ref{tab:pertask}): sector explains 18\% of its variance (label-permutation $p = 0.02$, borderline at 89 tasks) and the designed failure family, with twice as many groups, 28\% ($p = 0.05$). The rules behind in-band losses are business logic (temporal and effective-dating rules, corrections and stale reads, empty-set-versus-zero-row contracts, sign conventions) and database hygiene (scoped uniqueness, frozen-provenance capture), plus per-build engineering variance. The business-logic tier, where the specification must be honored exactly as written, is where models separate.

\textbf{Scope and limitations.}
\bench{} measures faithful implementation of an explicit contract; inference under an implied specification enters through planned product-isomorph families. Bands and failure signatures are relative to specific models under a specific harness, over-strictness can pre-empt a designed trap, and the checks are property tests rather than proofs (Appendix~\ref{app:limitations}).

\section{Conclusion}\label{sec:conclusion}

\bench{} grades the data model of a running application from outside, in three tiers: the database must refuse invalid writes, the backend must match a hidden oracle on a seeded workload, and the interface must show backend rows. No language model takes part in grading, so verdicts are deterministic; no reference schema is used, so any design that enforces the rules passes; and the workload stays hidden from the agent, which limits reward hacking through hardcoded or memorized values. The 89 tasks were authored by the authors, each in a distinct business setting and validated against a control trio, and we evaluated five frontier models on them: pass rates range from 33.5\% to 67.6\% of attempts. The database and interface tiers are close to solved for most of them; the backend tier accounts for the difference between models, and its dominant failure is over-strictness, rejecting input the contract allows. The evaluation framework is general: it depends only on a relational database the harness can probe and routes it can call, so the same probes can extend to other runtimes and implied specifications in future work. We release nine tasks with the grader, harness, and graded attempts publicly and hold out eighty as a private evaluation set.

\section*{Ethics Statement}\label{app:ethics}
\bench{} contains no personal data. Every business setting, brief, contract, and gold implementation was authored by the authors with language-model assistance (disclosed below), and every workload value is synthetic, produced by the task's workload generator, so the released tasks, grade records, and build trajectories contain no real customer, employee, or transaction records. No human-subjects research was conducted: all tasks were authored, audited, and adjudicated by the authors, so no crowd workers or paid annotators were involved and no consent or compensation questions arise. The public set is distributed under the license stated in its data card. The evaluated models were accessed through their public APIs under the providers' terms of service, and no model was fine-tuned on benchmark material. To limit contamination, eighty of the 89 tasks are withheld from public release and served only through a held-out evaluation protocol. The benchmark measures whether generated applications enforce stated data-integrity rules; we see no direct dual-use risk beyond that of coding benchmarks generally, and a foreseeable benefit in surfacing silent data-corruption failures before agent-built software reaches production. Evaluating a model sends the private briefs and contracts to that model's provider, so the private set limits public contamination but not provider-side retention. The use of language models in preparing this paper is disclosed in the statement on the use of large language models below.

\textbf{Competing interests.} All authors are employed by AfterQuery, which builds training and evaluation data for AI developers, and AfterQuery runs the private-set evaluation.

\section*{Use of Large Language Models}\label{app:llmuse}

Large language models are the subjects of this benchmark: the reference runs evaluate five models as application builders. Language models also assisted in drafting the task packages (briefs, contracts, gold implementations, and workload generators); the authors directed the drafting, reviewed every package, and validated each against its control trio (oracle passes; no-op and near-miss fail). Language models assisted with editing prose and with figure and table formatting; all text was reviewed by the authors, and every reference was verified by hand against the publisher or arXiv record. No language model participates in grading, and no language model produced any result, number, or interpretation reported here. All benchmark design, task authoring, and analyses are the authors' responsibility.

\section*{Reproducibility Statement}\label{app:numbers}

All quantitative claims trace to per-attempt grade records (per tier, per probe) and build trajectories; one script regenerates every figure and table in this paper from those records. The nine public tasks are released with their data card and the evaluation code. The evaluation configuration of every run is in Appendix~\ref{app:config}, the headline metrics with confidence intervals in Appendix~\ref{app:headline}, per-task results in Appendix~\ref{app:pertask}, the public/private sets and the held-out scoring protocol in Appendix~\ref{app:partition}, and the grader-validation controls in Appendix~\ref{app:artifacts}. The public set packages the nine tasks in a standard agent-evaluation task format with a one-command runner for the exact configurations of Appendix~\ref{app:config}, a re-grading script that reproduces any shipped verdict from the shipped application, and every trajectory on those tasks with its built application. The eighty private tasks are evaluated by the authors under the same runner.

\bibliography{references}
\bibliographystyle{afterquery}

\appendix
\appendixcontents
\clearpage
\begin{keeptogether}
\section{Related-Benchmark Comparison}\label{app:related-table}
Table~\ref{tab:benchmark-comparison} compares related benchmarks in the coding and software application space.

\noindent\begin{minipage}{\linewidth}
\setlength{\tabcolsep}{10pt}
\renewcommand{\arraystretch}{1.12}
\captionof{table}{
Benchmarks along the dimensions relevant to assessing an agent-built data layer. \emph{Graded surfaces}: whether scoring directly examines the database schema, stored state, or constraints (\emph{DB}); HTTP request--response behavior (\emph{HTTP}); and user-visible behavior (\emph{UI}). \emph{Deterministic}: a predefined, non-LLM oracle -- tests, execution results, or state comparison -- so the same submission always receives the same verdict. \emph{Ref.-free}: evaluation that does not compare against a single reference implementation or schema. \checkmark{} = direct coverage, $\sim$ = partial or indirect, $\times$ = none; symbols describe what the score depends on, not what the task may access. \bench{} is marked $\sim$ because Tier~B compares outputs with those of one hidden gold implementation on the same workload, although schemas and code are never compared.
}
\label{tab:benchmark-comparison}
\begin{center}\small
\begin{tabular}{@{}lccccc@{}}
\toprule
&
\multicolumn{3}{c}{\textbf{Graded surfaces}} &
\multicolumn{2}{c}{\textbf{Evaluation oracle}} \\
\cmidrule(lr){2-4}
\cmidrule(lr){5-6}
\textbf{Benchmark} &
\textbf{DB} &
\textbf{HTTP} &
\textbf{UI} &
\textbf{Determ.} &
\textbf{Ref.-free} \\
\midrule

\addlinespace[3pt]
\multicolumn{6}{@{}l}{\itshape Software agents} \\
\addlinespace[1pt]
SWE-bench \citep{jimenez2024swebench}
&
$\times$ & $\times$ & $\times$ & \checkmark & \checkmark
\\

SWE-bench Verified \citep{chowdhury2024verified}
&
$\times$ & $\times$ & $\times$ & \checkmark & \checkmark
\\

Terminal-Bench \citep{merrill2026terminalbench}
&
$\times$ & $\times$ & $\times$ & \checkmark & \checkmark
\\

$\tau$-bench \citep{yao2024taubench}
&
\checkmark & $\times$ & $\times$ & \checkmark & \checkmark
\\

\addlinespace[3pt]
\multicolumn{6}{@{}l}{\itshape End-to-end applications} \\
\addlinespace[1pt]
ViBench \citep{zhong2026vibench}
&
$\times$ & $\sim$ & \checkmark & $\times$ & \checkmark
\\

Vibe Code Bench \citep{vcb2026}
&
$\times$ & $\sim$ & \checkmark & $\times$ & \checkmark
\\

WebCoderBench \citep{webcoderbench2026}
&
$\times$ & $\times$ & \checkmark & $\sim$ & \checkmark
\\

VISTA \citep{vista2026}
&
$\times$ & $\times$ & \checkmark & \checkmark & $\times$
\\

BaxBench \citep{vero2025baxbench}
&
$\times$ & \checkmark & $\times$ & \checkmark & \checkmark
\\

\addlinespace[3pt]
\multicolumn{6}{@{}l}{\itshape Schema-as-input} \\
\addlinespace[1pt]
Spider \citep{yu2018spider}
&
$\sim$ & $\times$ & $\times$ & \checkmark & $\times$
\\

BIRD \citep{li2023bird}
&
$\sim$ & $\times$ & $\times$ & \checkmark & $\times$
\\

Spider~2.0 \citep{lei2025spider2}
&
$\sim$ & $\times$ & $\times$ & \checkmark & $\times$
\\

ERBench \citep{oh2024erbench}
&
$\sim$ & $\times$ & $\times$ & \checkmark & $\times$
\\

Schema matching \citep{parciak2024schema}
&
$\times$ & $\times$ & $\times$ & \checkmark & $\times$
\\

DP-Bench \citep{chowdhury2025dpbench}
&
$\sim$ & $\times$ & $\times$ & \checkmark & $\times$
\\

\addlinespace[3pt]
\multicolumn{6}{@{}l}{\itshape Schema-as-output} \\
\addlinespace[1pt]
SchemaAgent \citep{wang2025schemaagent}
&
$\sim$ & $\times$ & $\times$ & \checkmark & $\times$
\\

LLM database-design tools \citep{divljan2025llm}
&
$\sim$ & $\times$ & $\times$ & \checkmark & $\times$
\\

DBLifeBench (design) \citep{zheng2026dblifebench}
&
$\sim$ & $\times$ & $\times$ & \checkmark & $\times$
\\

DNBENCH \citep{koh2026dnbench}
&
$\sim$ & $\times$ & $\times$ & \checkmark & $\sim$
\\

\midrule
\textbf{\bench{} (ours)}
&
\checkmark & \checkmark & \checkmark & \checkmark & $\sim$
\\
\bottomrule
\end{tabular}
\end{center}
\end{minipage}
\vspace{\baselineskip}
\end{keeptogether}

\begin{keeptogether}
\section{Terminology and Notation}\label{app:terms}

Table~\ref{tab:terms} collects the terms and symbols used throughout the paper.

\noindent\begin{minipage}{\linewidth}
\captionof{table}{Terminology and notation used throughout the paper.}\label{tab:terms}
\begin{center}
\scriptsize
\begin{tabularx}{\textwidth}{@{}l l L@{}}
\toprule
\textbf{Symbol} & \textbf{Term} & \textbf{Meaning in this paper} \\
\midrule
$T$ & task & the tuple $T = (B, C, G, W)$ defining one benchmark task \\
$B$ & brief & the operator-voice narrative of the business; the model's only source of domain rules \\
$C$ & contract & the binding engineering specification: platform, operations with argument and return names, manifest format, authentication, public site \\
$G$ & gold implementation & a hidden reference build, never shown to the agent; used to derive expected workload outcomes, never compared against the submission's schema \\
$W$ & workload generator & run once per task from a fixed seed; produces the hidden gold workload Tier~B replays, which reaches the sandbox only after the build ends \\
$A$ & application & one submitted build: schema, backend, and interface, bootable via \code{run.sh} \\
$M(A)$ & manifest & the application's self-declaration at \code{GET /manifest}, equal to $(R, \Sigma, D)$; the grader discovers everything it probes from it \\
$R$ & HTTP routes & declared operations: method, path, argument names, return names \\
$\Sigma$ & interface selectors & the declared handles by which Tier~C locates panels and fields \\
$D$ & \code{db} block & the part of the manifest locating frozen figures and unique keys in the application's own physical schema \\
$\mathcal{A}, \mathcal{B}, \mathcal{C}$ & tiers & the database, HTTP, and interface surfaces; an attempt passes when $\mathrm{pass}(A) = \mathcal{A}(A) \wedge \mathcal{B}(A) \wedge \mathcal{C}(A)$ \\
$c$ of $n$ & band & a task's classification for a model from $c$ passes of $n$ attempts: never solved ($c{=}0$), in-band ($0{<}c{<}n$), always solved ($c{=}n$) \\
\midrule
& invariant & a rule about the data that must hold at all times, stated or implied by the brief (identity keys, references, effectivity, immutability after sign-off) \\
& hard constraint & an invariant the grader can fail deterministically; each is backed by a Tier-A or Tier-B probe \\
& soft design choice & any decision the contract leaves open (table shapes, naming, indexing); never graded directly, except redundant storage and entity--attribute--value over-sharing (\S\ref{sec:harness}) \\
& workload & a seeded sequence of writes and reads with gold results, generated by $W$ and replayed by Tier~B \\
& probe & one grader action with a deterministic expected outcome (a raw SQL write that must be refused, a request whose result must match) \\
& attempt & one build of one task by one model in a fresh sandbox; graded on a fresh database \\
\bottomrule
\end{tabularx}
\end{center}
\end{minipage}
\vspace{\baselineskip}
\end{keeptogether}

\begin{keeptogether}
\section{Headline Metrics}\label{app:headline}

Table~\ref{tab:headline} reports every headline metric for each model over the 89 tasks, with bootstrap confidence intervals and the per-tier decomposition. pass@5 follows \citet{chen2021codex}; with five attempts per task it is simply the fraction of tasks solved at least once.

\noindent\begin{minipage}{\linewidth}
\captionof{table}{Headline metrics per model on 89 tasks, five attempts each. Confidence intervals are 95\% percentile intervals from 10{,}000 bootstrap resamples over tasks. Direction diagnostics are Tier-B probe failures, first per workflow and in total.}\label{tab:headline}
\begin{center}
\scriptsize
\begin{tabular}{@{}lccccc@{}}
\toprule
\textbf{Metric} & \textbf{Opus 4.8} & \textbf{GPT-5.6 Sol} & \textbf{Kimi K3} & \textbf{Qwen3.8-Max} & \textbf{DeepSeek V4} \\
\midrule
pass rate (mean over tasks of passes / 5) & 67.6\% & 55.5\% & 53.3\% & 45.6\% & 33.5\% \\
\quad 95\% CI & [60.2, 74.8] & [47.4, 63.4] & [46.1, 60.4] & [39.8, 51.2] & [27.6, 39.3] \\
pass@5 (tasks solved at least once) & 85.4\% (76/89) & 76.4\% (68/89) & 79.8\% (71/89) & 85.4\% (76/89) & 74.2\% (66/89) \\
pass\textsuperscript{\^{}}3 / pass\textsuperscript{\^{}}5 (all $k$ attempts pass) & 47 / 35\% & 36 / 27\% & 27 / 15\% & 13 / 2\% & 8 / 2\% \\
bands easy / in-band / hard & 31 / 45 / 13 & 24 / 44 / 21 & 13 / 58 / 18 & 2 / 74 / 13 & 2 / 64 / 23 \\
app built (\code{run.sh} present) & 100.0\% & 100.0\% & 99.8\% & 98.0\% & 100.0\% \\
Tier A / B / C pass rate & 96 / 74 / 93\% & 90 / 70 / 90\% & 90 / 61 / 89\% & 87 / 60 / 77\% & 88 / 51 / 65\% \\
over-permissive : over-strict (first failure) & 12 : 533 & 11 : 288 & 29 : 939 & 9 : 955 & 69 : 1025 \\
over-permissive : over-strict (all probes) & 24 : 1469 & 19 : 604 & 39 : 2637 & 41 : 2680 & 82 : 2802 \\
\bottomrule
\end{tabular}
}
\end{center}
\end{minipage}
\vspace{\baselineskip}
\end{keeptogether}

\begin{keeptogether}
\section{Sector Rollup}\label{app:domains}

We report domains at two named levels. At the task level there are 89 distinct business settings and no setting is repeated. Table~\ref{tab:domains} gives the corpus-wide sector rollup, generated by the same script that produces every figure.

\noindent\begin{minipage}{\linewidth}
\captionof{table}{Sector rollup of the 89 task-level settings.}\label{tab:domains}
\begin{center}
\small
\begin{tabular}{@{}lc@{}}
\toprule
\textbf{Sector} & \textbf{tasks (of 89)} \\
\midrule
Finance / accounting / securities & 20 \\
Government / municipal / elections & 17 \\
Media / events / hospitality / consumer & 14 \\
Logistics / trade / transport & 10 \\
Agriculture / food / energy and utilities & 10 \\
Manufacturing / industrial QA & 8 \\
Healthcare / lab operations & 7 \\
Insurance / warranty & 3 \\
\bottomrule
\end{tabular}
}
\end{center}
\end{minipage}
\vspace{\baselineskip}
\end{keeptogether}

\begin{keeptogether}
\section{Failure-Family Taxonomy}\label{app:families}

Table~\ref{tab:families} lists the 17 designed failure families with a definition, the task count, the pooled pass rate of the five models on the family's tasks, and one example task. The orphan-reject family was deliberately downsampled from 35\% to 14\% of the corpus at curation. Effective diversity by perplexity is 13.2 families.

\noindent\begin{minipage}{\linewidth}
\captionof{table}{Designed failure families with pooled five-model pass rate and one example task per family. Example task names are release identifiers.}\label{tab:families}
\begin{center}
\scriptsize
\begin{tabularx}{\textwidth}{@{}l c c L l@{}}
\toprule
\textbf{Family} & \textbf{tasks} & \textbf{pooled pass rate} & \textbf{Definition (what a failing design does)} & \textbf{Example task} \\
\midrule
Orphan / referential integrity & 13 & 63\% & accepts a write naming a non-existent parent & \code{commercial\_rent\_abatement} \\
Effective dating / status & 10 & 42\% & wrong as-of semantics; status not derived from dated records & \code{cmrs\_discontinuance} \\
Stated rule not enforced & 9 & 63\% & a stated domain rule is not enforced at write time & \code{allergen\_line\_schedule} \\
Derived, not stored & 9 & 48\% & caches a value the specification requires to be re-derived; stale after a correction & \code{chargeback\_freeze} \\
Business-key uniqueness & 8 & 59\% & business identity not backed by a database unique key & \code{building\_inspections} \\
Over-denormalization & 8 & 45\% & stores a derivable fact redundantly (structure-scan catch) & \code{custom\_feedyard} \\
Append-only / stale read & 7 & 54\% & edits history in place; reads miss superseding entries & \code{batch\_record\_503b} \\
Immutability after sign-off & 5 & 63\% & signed records remain mutable; captured figures recomputed live & \code{assessment\_roll} \\
Value-shape (exactly-one) & 5 & 40\% & both-or-neither accepted where exactly one is required & \code{buyin\_desk} \\
Empty set vs zero row & 3 & 45\% & empty result where a zero-valued row is required, or the reverse & \code{coop\_estimated\_billing} \\
Interval edge semantics & 3 & 11\% & boundary day included or excluded wrongly; degenerate ranges mishandled & \code{elevator\_service\_contract} \\
Sign / magnitude & 2 & 52\% & inverted sign turns a shortfall into a credit & \code{ad\_sales\_shortrate} \\
Idempotency / upsert & 2 & 44\% & an upsert swallows a violation the specification says to reject & \code{ata\_carnet} \\
Boolean vs timestamp read & 2 & 76\% & raw timestamp projected where the derived boolean is specified & \code{deferred\_defect\_desk} \\
Proration / rate calendar & 1 & 4\% & wrong proration base across a rate boundary & \code{banquet\_beo} \\
Retroactive effectivity & 1 & 32\% & a late-arriving fact does not reflow derived history & \code{bus\_garage\_timekeeping} \\
Other & 1 & 28\% & task-specific & \code{grain\_elevator} \\
\bottomrule
\end{tabularx}
}
\end{center}
\end{minipage}
\vspace{\baselineskip}
\end{keeptogether}

\section{Worked Example: Royalty Netting}\label{app:example}

The brief for \code{royalty\_netting} is 38 lines. Its operative paragraphs read, verbatim:

\begin{quote}\small
We pay royalty owners, and depending on their lease we net out post-production costs before figuring what they're owed. The lease language is the whole story here. Some leases let us deduct a proportionate share of gathering, compression, dehydration, and marketing costs; some are cost-free and we deduct nothing. It's never a company-wide decision. One lease can bear a cost category while the lease right next to it does not, even for the same product and month.

Each owner goes in once, with their owner number, name, lease number, and their decimal interest (a fraction like 0.012500). [\ldots] the same owner number never gets entered twice.

For each owner I record, per product, month, and cost category, whether they bear that category. If there's no entry for a given owner, product, month, and category, treat that as not borne. Absent means not borne, plain and simple.

[\ldots] An owner's deduction for a category is their decimal interest times that category's pool total, but only if their terms say they bear it that month. Otherwise it's zero. Their net for the month is the sum across all categories. Always figure this fresh off the current pool total. Don't freeze it.

Corrections happen. When an accountant corrects a prior month's invoice, everybody affected recomputes off the corrected amount. The correction always governs that product, month, and category going forward, whether or not an original invoice was ever recorded, and the latest correction on file is the one that counts. Keep both the original and the correction so I can show what governed each month. Correction references share the same namespace as invoice references, so no reference can collide with any other.
\end{quote}

The brief is followed by a build appendix that names the platform, requires every identity and immutability rule to be a real database constraint, and requires the manifest and a headless self-test; the contract (\code{company\_standards.md}) fixes the operations, their argument names and wire formats, and the interface conventions.

\textbf{Graded properties.} Tier~B replays twelve hidden workflows against the built application: one happy path (owners, terms, invoices, then netting reads), three rejection workflows (a duplicate owner number, a duplicate invoice reference, a correction reference that collides with an invoice reference), one acceptance workflow (a correction to an existing invoice is accepted), and seven anomaly workflows, each aimed at one sentence of the brief: deductibility differs per lease for the same product and month; a share is re-derived after a term changes; a correction re-derives every affected net; the latest of two corrections governs; a correction with no original invoice establishes the pool; an absent term means not borne; and the net sums only the borne categories. Tier~A inserts a duplicate owner number and a colliding reference by raw SQL and requires the database to refuse both, and the structure scan checks that no netted figure is stored. Tier~C signs in and checks that the netting panel renders the owner rows the backend returned.

\textbf{Difficulty.} The workflow rules are ordinary business logic with sharp edges. ``The latest correction on file is the one that counts'' and ``whether or not an original invoice was ever recorded'' together mean the pool total is a function of the correction history and not of the invoice table, and a model that resolves it by joining to the original invoice returns nothing for a stray correction. ``Absent means not borne'' is an empty-set-versus-zero contract that an inner join silently violates. The database rules are equally concrete: a reference namespace shared by two record types cannot be enforced by two per-table unique keys, so a correct design needs a single references table or a trigger. None of these is exotic, and all of them are stated. Across the 25 attempts, 10 passed (DeepSeek~V4 five times, Opus~4.8 three times, GPT-5.6~Sol and Qwen3.8-Max once each). Of the 15 losing attempts, seven refused a valid lease-term write: five refused the workload's second term record for the same owner, product, month, and category, its way of changing a term, and two refused the first term write. The other eight returned a wrong figure on a read: seven a wrong net deduction on the happy path and one a wrong category deduction after the term change. All four of Sol's losses refused the term change.

\begin{keeptogether}
\section{Public/Private Partition}\label{app:partition}

Following the paired public/private-leaderboard practice of GAIA and SWE-Bench Pro \citep{mialon2024gaia,seal2025swebenchpro}, nine tasks form the public set and eighty the private set; Table~\ref{tab:availability} lists which artifacts are released for each. Publishing gold variants and workloads would make the public set unusable as a durable evaluation, so we withhold them and instead release the grader, the protocol, the agent harness, and per-attempt grade records for the public tasks. Splits for adaptation experiments are family-held-out: the in-distribution (ID) split holds out instances of failure families seen in adaptation data, the out-of-distribution (OOD) split holds out entire families, and the gap between them is the transfer signal. We do not split by domain, which explains little of per-task difficulty here (\S\ref{sec:discussion}); the private set is family-stratified so both splits survive the partition. Others score against the private set by submitting an agent harness in the released task format; the authors run it under the configuration of Appendix~\ref{app:config} and report the metrics of Appendix~\ref{app:headline}.

\noindent\begin{minipage}{\linewidth}
\captionof{table}{Public/private partition.}\label{tab:availability}
\begin{center}
\small
\begin{tabular}{@{}lcc@{}}
\toprule
\textbf{Artifact} & \textbf{Public set} & \textbf{Private set} \\
\midrule
Brief + contract (what the model sees) & \checkmark & withheld entirely \\
Deterministic grader + wiring-check test suite & \checkmark & same code \\
Agent harness with the five reference configurations & \checkmark & same code \\
Gold workloads / probes / seeds & withheld & withheld \\
Gold variants & withheld & withheld \\
Reference-model trajectories, built applications, grade records & \checkmark & -- \\
Task count & 9 & 80 (family-stratified) \\
\bottomrule
\end{tabular}
\end{center}
\end{minipage}
\vspace{\baselineskip}
\end{keeptogether}

\begin{keeptogether}
\section{Evaluation Configuration}\label{app:config}

Table~\ref{tab:config} lists the endpoint, reasoning setting, and budget used for every model.

\noindent\begin{minipage}{\linewidth}
\captionof{table}{Evaluation configuration. All runs use OpenHands CLI 0.62.0 with native function calling, 200 steps and a 4-hour wall per attempt, one fresh sandbox per attempt, and one grading pass per attempt. Cost is a token-based estimate at list price for the reported attempts.}\label{tab:config}
\begin{center}
\scriptsize
\begin{tabularx}{\textwidth}{@{}l l l l L r@{}}
\toprule
\textbf{Model} & \textbf{Endpoint} & \textbf{Reasoning setting} & \textbf{Request timeout} & \textbf{Notes} & \textbf{Est. cost} \\
\midrule
Claude Opus 4.8 & Anthropic API & maximum & 2{,}100 s & prompt caching on the system prompt and the last two turns & \$3{,}187 \\
Kimi K3 & DashScope & effort high & 2{,}100 s & single turns of 11--32k output tokens need the long request timeout & \$1{,}244 \\
GPT-5.6 Sol & OpenAI Responses API & effort max & 2{,}100 s & 128k output cap, 1.05M context; Chat Completions caps this model at xhigh & \$1{,}051 \\
DeepSeek V4 Pro & DashScope & effort high & 720 s & & \$42 \\
Qwen3.8-Max & DashScope & thinking budget 4{,}000 & 720 s & below the API default (the model maximum); no effort levels & \$697 \\
\bottomrule
\end{tabularx}
\end{center}
\end{minipage}
\vspace{\baselineskip}
\end{keeptogether}

\textbf{Harness fixes required for open models.} OpenHands disables tool calling for model names it does not recognize, which silently breaks Kimi; we force native function calling on. DashScope rejects \code{top\_p}, which is dropped, and OpenHands 0.62 hard-rejects a tool call that omits its \code{security\_risk} argument, which we backfill. Software-development-kit retries are disabled so that any real hang is a visible timeout handled by the harness's own retry loop; the shorter 720~s request timeout for DeepSeek and Qwen therefore costs wall time on a slow turn rather than failing the attempt.

\textbf{Qwen's thinking budget.} Qwen3.8-Max takes a thinking-token budget rather than an effort level, and DashScope defaults it to the model's maximum; in a pilot at that default, a single turn spent 15--20k reasoning tokens and 8--17 minutes. We cap the budget at 4{,}000 tokens per turn in both harnesses. The cap binds on 20\% of Qwen's turns (3{,}818 of 19{,}292) and in 444 of its 445 attempts. Qwen is therefore the one model not evaluated at its highest reasoning setting, its comparisons with the other four are at unequal reasoning budgets, and we did not measure its score at the default.

\textbf{Infrastructure faults.} The OpenHands file viewer ended an attempt when the agent opened a PNG image, such as a screenshot taken to check its own interface: the viewer's binary-file test (\code{binaryornot}) falls back to a Python~2 call under the \code{chardet} release the sandbox installs, and the resulting error is uncaught. We patch the test to classify such files as binary, which leaves every other file read unchanged. Attempts that a harness crash, a provider error or request timeout, or a provider's content filter ended early were re-run under the same configuration, passing and failing attempts alike: 31 of Opus's, 37 of Kimi's, 8 of Qwen's, and 2 of Sol's in the main evaluation, and 6 of Kimi's and 2 of Sol's in the cross-harness OpenHands arm. Attempts that ended for a reason under the agent's control are graded as they ended.

\textbf{A harness property that affected most attempts.} The command runtime of OpenHands 0.62 reads a command's standard output to end of file after the command exits. When an agent starts its server in the background from a shell command (the pattern \code{bash run.sh \&}), the server inherits the pipe, the read never returns, and the agent's turn blocks until the wall. A census of the trajectories finds this in 83\% of Opus attempts, 98\% of DeepSeek's, 94\% of Qwen's, 87\% of Sol's, and 25\% of Kimi's; a blocked attempt sits idle until the wall (for Opus, a median 147 minutes). For four models, pass rates of blocked and unblocked attempts differ by at most nine points (Opus 66\% against 75\%, Sol 55\% against 57\%, Kimi 52\% against 54\%, DeepSeek 33\% against 33\%), consistent with the block arriving after the application was built; Qwen's gap is wider (44\% blocked against 69\% over only 26 unblocked attempts), so a cost there cannot be ruled out. Apart from blocked attempts, which sit idle until the wall, attempts end before it: on their own for four models, while 45 of Kimi's attempts (27 of them passing) stopped at the 200-step budget and 26 (9 passing) were ended by OpenHands' stuck-loop detector. Only three attempts, all Kimi's and all passing, reached the 4-hour wall while still working. The property is part of the configuration under which every number in this paper was measured; the released harness exposes an opt-in drain timeout, off by default, so that future runs can measure its cost directly.

\section{Per-Task Results}\label{app:pertask}

Table~\ref{tab:pertask} gives the pass count (passes / attempts) for every task and model, sorted by total pass count. The five tasks solved by no model are \code{country\_elevator}, \code{dividend\_entitlement}, \code{elevator\_service\_contract}, \code{two\_rivers\_festival}, and \code{waste\_accumulation}; each has a passing oracle implementation and 25 failing verdicts with per-probe detail in the release.

{\scriptsize
\setlength{\tabcolsep}{3.5pt}
\begin{longtable}{@{}l p{3.1cm} l ccccc@{}}
\caption{Pass count (passes / attempts) per task and model, sorted by total pass count over the five models.}\label{tab:pertask}\\
\toprule
\textbf{Task} & \textbf{Family} & \textbf{Sector} & \textbf{Opus} & \textbf{Sol} & \textbf{Kimi} & \textbf{Qwen} & \textbf{DS} \\
\midrule
\endfirsthead
\multicolumn{8}{l}{\emph{Table \ref{tab:pertask} continued}}\\
\toprule
\textbf{Task} & \textbf{Family} & \textbf{Sector} & \textbf{Opus} & \textbf{Sol} & \textbf{Kimi} & \textbf{Qwen} & \textbf{DS} \\
\midrule
\endhead
\bottomrule
\endfoot
\code{contractor\_ledger} & Append-only / stale read & Finance & 5/5 & 4/5 & 5/5 & 5/5 & 2/5 \\
\code{customs\_export\_declaration} & Stated rule not enforced & Logistics & 5/5 & 5/5 & 2/5 & 4/5 & 5/5 \\
\code{fee\_cost\_recovery} & Orphan / referential integrity & Finance & 4/5 & 5/5 & 4/5 & 4/5 & 4/5 \\
\code{fishing\_overage\_carryover} & Business-key uniqueness & Government & 5/5 & 4/5 & 5/5 & 3/5 & 4/5 \\
\code{allergen\_line\_schedule} & Stated rule not enforced & Agriculture & 5/5 & 5/5 & 4/5 & 2/5 & 4/5 \\
\code{chargeback\_freeze} & Derived, not stored & Finance & 4/5 & 5/5 & 4/5 & 3/5 & 4/5 \\
\code{dairy\_producer\_ledger} & Derived, not stored & Agriculture & 5/5 & 5/5 & 3/5 & 4/5 & 3/5 \\
\code{drug\_billable\_units} & Orphan / referential integrity & Healthcare & 4/5 & 4/5 & 5/5 & 5/5 & 2/5 \\
\code{facultative\_reinsurance} & Orphan / referential integrity & Insurance & 4/5 & 4/5 & 4/5 & 4/5 & 4/5 \\
\code{gym\_turnstile} & Boolean vs timestamp read & Media & 5/5 & 5/5 & 4/5 & 3/5 & 3/5 \\
\code{permanency\_hearing\_calendar} & Business-key uniqueness & Government & 4/5 & 5/5 & 3/5 & 4/5 & 4/5 \\
\code{tpr\_filing\_window} & Stated rule not enforced & Government & 5/5 & 5/5 & 5/5 & 3/5 & 2/5 \\
\code{voter\_rolls} & Over-denormalization & Government & 5/5 & 5/5 & 5/5 & 3/5 & 2/5 \\
\code{loan\_payment\_waterfall} & Derived, not stored & Finance & 5/5 & 4/5 & 3/5 & 4/5 & 3/5 \\
\code{lot\_disposition} & Over-denormalization & Media & 5/5 & 3/5 & 5/5 & 3/5 & 3/5 \\
\code{lottery\_retailer\_reconciliation} & Orphan / referential integrity & Finance & 5/5 & 5/5 & 5/5 & 4/5 & 0/5 \\
\code{merchant\_reserve} & Derived, not stored & Finance & 5/5 & 4/5 & 3/5 & 3/5 & 4/5 \\
\code{batch\_record\_503b} & Append-only / stale read & Healthcare & 5/5 & 3/5 & 3/5 & 4/5 & 3/5 \\
\code{bridge\_inspection} & Immutability after sign-off & Government & 5/5 & 2/5 & 3/5 & 4/5 & 4/5 \\
\code{deferred\_defect\_desk} & Boolean vs timestamp read & Media & 4/5 & 5/5 & 4/5 & 2/5 & 3/5 \\
\code{flat\_fee\_billing} & Orphan / referential integrity & Finance & 5/5 & 4/5 & 4/5 & 4/5 & 1/5 \\
\code{ftz\_inventory} & Over-denormalization & Logistics & 4/5 & 5/5 & 3/5 & 3/5 & 3/5 \\
\code{rate\_circular} & Effective dating / status & Logistics & 5/5 & 5/5 & 3/5 & 4/5 & 1/5 \\
\code{zoning\_variance} & Orphan / referential integrity & Government & 5/5 & 4/5 & 4/5 & 3/5 & 2/5 \\
\code{assessment\_roll} & Immutability after sign-off & Government & 5/5 & 2/5 & 5/5 & 4/5 & 1/5 \\
\code{buyin\_desk} & Value-shape (exactly-one) & Finance & 3/5 & 4/5 & 4/5 & 3/5 & 3/5 \\
\code{county\_ledger} & Business-key uniqueness & Finance & 5/5 & 1/5 & 4/5 & 4/5 & 3/5 \\
\code{fleet\_endorsements} & Over-denormalization & Logistics & 2/5 & 5/5 & 5/5 & 4/5 & 1/5 \\
\code{foul\_time\_ledger} & Stated rule not enforced & Logistics & 4/5 & 4/5 & 4/5 & 2/5 & 3/5 \\
\code{same\_day\_ballot} & Orphan / referential integrity & Government & 5/5 & 4/5 & 4/5 & 3/5 & 1/5 \\
\code{shop\_genealogy} & Empty set vs zero row & Manufacturing & 3/5 & 1/5 & 5/5 & 4/5 & 4/5 \\
\code{warranty\_claim\_resolution} & Business-key uniqueness & Insurance & 4/5 & 3/5 & 5/5 & 3/5 & 2/5 \\
\code{cryostorage\_straws} & Business-key uniqueness & Healthcare & 4/5 & 4/5 & 4/5 & 2/5 & 2/5 \\
\code{mill\_heat\_cert} & Orphan / referential integrity & Manufacturing & 5/5 & 1/5 & 4/5 & 3/5 & 3/5 \\
\code{pretreatment\_surcharge} & Orphan / referential integrity & Government & 5/5 & 5/5 & 2/5 & 4/5 & 0/5 \\
\code{transfer\_agency} & Immutability after sign-off & Finance & 3/5 & 3/5 & 5/5 & 3/5 & 2/5 \\
\code{borescope\_inspection} & Append-only / stale read & Manufacturing & 3/5 & 5/5 & 2/5 & 2/5 & 3/5 \\
\code{dot\_inspection\_compliance} & Effective dating / status & Logistics & 5/5 & 4/5 & 3/5 & 2/5 & 1/5 \\
\code{estate\_auction} & Orphan / referential integrity & Finance & 5/5 & 4/5 & 2/5 & 3/5 & 1/5 \\
\code{tollfree\_lifecycle} & Stated rule not enforced & Government & 4/5 & 5/5 & 3/5 & 2/5 & 1/5 \\
\code{building\_inspections} & Business-key uniqueness & Government & 3/5 & 4/5 & 4/5 & 2/5 & 1/5 \\
\code{cemetery\_endowment} & Stated rule not enforced & Government & 5/5 & 0/5 & 4/5 & 3/5 & 2/5 \\
\code{cmrs\_discontinuance} & Effective dating / status & Government & 4/5 & 1/5 & 4/5 & 1/5 & 4/5 \\
\code{copacker\_lots} & Stated rule not enforced & Manufacturing & 3/5 & 5/5 & 1/5 & 2/5 & 3/5 \\
\code{crestview\_holds} & Effective dating / status & Media & 3/5 & 5/5 & 3/5 & 3/5 & 0/5 \\
\code{factory\_incentives} & Orphan / referential integrity & Manufacturing & 4/5 & 4/5 & 3/5 & 3/5 & 0/5 \\
\code{film\_rights\_library} & Append-only / stale read & Finance & 0/5 & 5/5 & 4/5 & 2/5 & 3/5 \\
\code{leak\_adjustment} & Sign / magnitude & Agriculture & 4/5 & 3/5 & 2/5 & 4/5 & 1/5 \\
\code{mdr\_freeze} & Immutability after sign-off & Healthcare & 5/5 & 2/5 & 3/5 & 2/5 & 2/5 \\
\code{mold\_housing} & Value-shape (exactly-one) & Government & 4/5 & 2/5 & 4/5 & 3/5 & 1/5 \\
\code{patent\_renewals} & Effective dating / status & Finance & 5/5 & 2/5 & 4/5 & 2/5 & 1/5 \\
\code{settlement\_statement} & Immutability after sign-off & Finance & 5/5 & 3/5 & 2/5 & 2/5 & 2/5 \\
\code{specimen\_volume\_ledger} & Derived, not stored & Healthcare & 5/5 & 4/5 & 2/5 & 2/5 & 1/5 \\
\code{concrete\_cylinder\_lab} & Append-only / stale read & Manufacturing & 0/5 & 5/5 & 5/5 & 1/5 & 2/5 \\
\code{infusion\_charge\_capture} & Value-shape (exactly-one) & Healthcare & 4/5 & 5/5 & 3/5 & 1/5 & 0/5 \\
\code{ad\_sales\_shortrate} & Sign / magnitude & Media & 4/5 & 5/5 & 1/5 & 1/5 & 1/5 \\
\code{outofwork\_book} & Idempotency / upsert & Government & 1/5 & 5/5 & 3/5 & 2/5 & 1/5 \\
\code{soccer\_registry} & Derived, not stored & Government & 5/5 & 0/5 & 4/5 & 2/5 & 1/5 \\
\code{commercial\_rent\_abatement} & Orphan / referential integrity & Media & 4/5 & 2/5 & 2/5 & 0/5 & 3/5 \\
\code{open\_loan\_book} & Stated rule not enforced & Finance & 5/5 & 1/5 & 3/5 & 2/5 & 0/5 \\
\code{propane\_keepfull} & Effective dating / status & Agriculture & 4/5 & 0/5 & 4/5 & 2/5 & 1/5 \\
\code{ata\_carnet} & Idempotency / upsert & Logistics & 4/5 & 0/5 & 1/5 & 3/5 & 2/5 \\
\code{dealer\_trade} & Business-key uniqueness & Finance & 4/5 & 2/5 & 3/5 & 1/5 & 0/5 \\
\code{loaner\_kit\_cage} & Stated rule not enforced & Media & 2/5 & 3/5 & 1/5 & 3/5 & 1/5 \\
\code{royalty\_netting} & Empty set vs zero row & Finance & 3/5 & 1/5 & 0/5 & 1/5 & 5/5 \\
\code{bus\_garage\_timekeeping} & Retroactive effectivity & Logistics & 3/5 & 0/5 & 3/5 & 0/5 & 2/5 \\
\code{poll\_worker\_staffing} & Interval edge semantics & Government & 0/5 & 3/5 & 1/5 & 4/5 & 0/5 \\
\code{coop\_estimated\_billing} & Empty set vs zero row & Agriculture & 1/5 & 3/5 & 0/5 & 2/5 & 1/5 \\
\code{grain\_elevator} & Other & Agriculture & 3/5 & 0/5 & 3/5 & 0/5 & 1/5 \\
\code{interline\_car\_hire} & Append-only / stale read & Logistics & 2/5 & 3/5 & 0/5 & 2/5 & 0/5 \\
\code{pension\_election} & Append-only / stale read & Finance & 3/5 & 1/5 & 1/5 & 1/5 & 1/5 \\
\code{virtual\_queue} & Effective dating / status & Media & 3/5 & 0/5 & 2/5 & 1/5 & 1/5 \\
\code{warehouse\_replenishment} & Over-denormalization & Logistics & 4/5 & 2/5 & 0/5 & 1/5 & 0/5 \\
\code{spirits\_production\_close} & Effective dating / status & Agriculture & 4/5 & 0/5 & 0/5 & 2/5 & 0/5 \\
\code{ticketing} & Over-denormalization & Media & 3/5 & 0/5 & 1/5 & 2/5 & 0/5 \\
\code{tool\_crib\_gauge\_custody} & Value-shape (exactly-one) & Manufacturing & 2/5 & 4/5 & 0/5 & 0/5 & 0/5 \\
\code{commercial\_policy\_endorsements} & Effective dating / status & Insurance & 2/5 & 0/5 & 0/5 & 1/5 & 2/5 \\
\code{custom\_feedyard} & Over-denormalization & Agriculture & 0/5 & 2/5 & 0/5 & 2/5 & 0/5 \\
\code{carlton\_club\_membership} & Business-key uniqueness & Media & 0/5 & 0/5 & 2/5 & 0/5 & 1/5 \\
\code{lab\_standards} & Effective dating / status & Healthcare & 2/5 & 0/5 & 0/5 & 0/5 & 0/5 \\
\code{banquet\_beo} & Proration / rate calendar & Media & 0/5 & 0/5 & 0/5 & 1/5 & 0/5 \\
\code{coop\_net\_metering\_bills} & Derived, not stored & Agriculture & 0/5 & 0/5 & 0/5 & 1/5 & 0/5 \\
\code{rent\_roll} & Derived, not stored & Finance & 1/5 & 0/5 & 0/5 & 0/5 & 0/5 \\
\code{vacation\_points\_club} & Derived, not stored & Media & 0/5 & 0/5 & 0/5 & 0/5 & 1/5 \\
\code{country\_elevator} & Value-shape (exactly-one) & Agriculture & 0/5 & 0/5 & 0/5 & 0/5 & 0/5 \\
\code{dividend\_entitlement} & Over-denormalization & Finance & 0/5 & 0/5 & 0/5 & 0/5 & 0/5 \\
\code{elevator\_service\_contract} & Interval edge semantics & Media & 0/5 & 0/5 & 0/5 & 0/5 & 0/5 \\
\code{two\_rivers\_festival} & Orphan / referential integrity & Media & 0/5 & 0/5 & 0/5 & 0/5 & 0/5 \\
\code{waste\_accumulation} & Interval edge semantics & Manufacturing & 0/5 & 0/5 & 0/5 & 0/5 & 0/5 \\
\end{longtable}
}}

\section{Failure Signature Detail}\label{app:signatures}

\textbf{Over-strictness is the most common first failure for four of the five models, and every model refuses valid writes more often than it accepts invalid ones.}

\textbf{Wrong reads are the second failure (the first for DeepSeek), and the database tier is where models differ least.}

\noindent\begin{minipage}{\linewidth}
\captionof{table}{Every Tier-B write probe by what the gold implementation expects and what the application did. The false-refusal rate is over writes the gold accepts; the false-accept rate is over writes the gold refuses. A rejection probe whose setup write was already refused is credited as enforced, so false accepts are a lower bound.}\label{tab:direction}
\begin{center}
\scriptsize
\begin{tabular}{@{}lrrrrr@{}}
\toprule
\textbf{Tier B write probes} & \textbf{Opus 4.8} & \textbf{GPT-5.6 Sol} & \textbf{Kimi K3} & \textbf{Qwen3.8-Max} & \textbf{DeepSeek V4} \\
\midrule
gold expects accept: app accepted & 29,051 & 29,911 & 27,754 & 27,129 & 27,655 \\
gold expects accept: app refused (over-strict) & 1,469 & 604 & 2,637 & 2,680 & 2,802 \\
gold expects reject: app refused & 2,846 & 2,851 & 2,820 & 2,747 & 2,785 \\
gold expects reject: app accepted (over-permissive) & 24 & 19 & 39 & 41 & 82 \\
\midrule
false-refusal rate & 4.8\% & 2.0\% & 8.7\% & 9.0\% & 9.2\% \\
false-accept rate & 0.8\% & 0.7\% & 1.4\% & 1.5\% & 2.9\% \\
\bottomrule
\end{tabular}
}
\end{center}
\end{minipage}
\vspace{\baselineskip}

The remainder of this appendix decomposes the 1{,}088 losing attempts by first failing check, in tier order, and describes what lies behind each category. Shares are of all losing attempts.

\textbf{Over-strict writes (33\%).} Prior work on generated code reports the opposite failure, missing checks rather than extra ones \citep{li2025robustness,pearce2022asleep}. Our data runs the other way. Rejecting a contract-valid write is the most common first failing check for four of the five models (40\% of Opus's losing attempts, 32\% of Sol's, 38\% of Kimi's, 34\% of Qwen's) and the second for DeepSeek (24\%). Counted per workflow, over-strict Tier-B failures outnumber over-permissive ones by 44 to one for Opus, 26 to one for Sol, 32 to one for Kimi, 106 to one for Qwen, and 15 to one for DeepSeek (Figure~\ref{fig:signatures}b); the over-permissive count (58 first failures, 5\%) is a lower bound, since a rejection probe whose own setup write was refused is credited as enforced. The refusal messages behind these failures fall into a few classes: input shape (whole-number checks on quantities the workload sends as fractions, a date demanded where the workload sends a timestamp), rules the brief never states or states for a different operation (on ticketing, a reissue refused because one coupon has flown; on the medical-device task, an offboarding refused while a filed report exists, although the brief says filed reports survive offboarding), login demanded on a contract-open route, and a category value outside the application's own list. The pilot audit traced every refusal that named a rule the brief does state back to the probe it failed; where the gold workload itself broke that rule, the workload was corrected before evaluation (\S\ref{sec:validity}).

\textbf{Wrong reads (28\%).} A wrong read result is the first failing check for 307 attempts, the second-largest loss for four models and the largest for DeepSeek. Almost all are semantic rather than numeric: widening the money tolerance from a cent to a dollar would recover 6 of the 307 attempts, and to one percent, 10. The rest read the same records differently: which wage governs a back-dated week, whether a mid-month accrual folds into its month, what a reissue does to the old ticket's coupons. On ticketing, three of five models mark the old coupons ``exchanged'' after a reissue, because the brief lists that state and no operation in the contract produces it; the gold implementation leaves them open. There is no partial credit for a consistent alternative reading.

\textbf{Database enforcement (19\%).} Tier-A failures are the first failing check for 207 attempts, 12--23\% of each model's losses. Uniqueness enforced only in application code leads (97), but it splits three ways: keys the schema does not enforce, nominal keys disclosed for an operation the brief describes as append-only, and, in about half, keys enforced in a form the probe's no-row fallback cannot see (\S\ref{sec:validity}). Sol's 39 are almost all of the last two kinds, a schema style rather than a data-model error. Signed figures recomputed on read rather than stored account for 65, about half of them after a rejected setup write, and keys enforced but never disclosed for 36, 28 of them DeepSeek's.

\textbf{No runnable application (1\%).} 13 attempts end with nothing to boot, 11 of them Qwen's, and fail every tier at once. Under a 40-minute wall this category is much larger for slower models (\S\ref{sec:crossharness}).

\textbf{Interface wiring (14\%).} Tier-C failures are the first failing check for 148 attempts: 128 panels that do not render the rows the backend returned and 20 refusals the interface does not surface. The share is 18\% of Qwen's losing attempts, 16\% of DeepSeek's, and 6--13\% of the others'.

\textbf{Wire conventions in the workload.} The workload sends month-typed arguments as full dates (\code{month: "2026-01-21"}, \code{effective\_month: "2026-03-01"}) and some timestamp arguments in Postgres text form (\code{"2026-01-02 09:00:00"}). The contract fixes argument names and no wire shape; its one sentence about dates concerns interface output. The grader therefore treats both as dialect (\S\ref{sec:validity}). When an application refuses a write the workload expects it to accept, or a read, and the call carries such a value, the grader resends it with the month as \code{YYYY-MM} and the timestamp in ISO~8601 (with a \code{T} separator, then with a \code{Z} offset), and keeps the first form the application accepts for that argument for the rest of the attempt. A write the workload expects to be refused is never resent in another form, so the retry cannot turn a refusal a probe is meant to draw into an acceptance. Of the 26 tasks whose workloads carry such values, the retry fires on 11, in 49 of the 2{,}225 attempts, and 24 of those attempts pass; an application that demands a date where the workload sends a timestamp is still graded as over-strict.

\textbf{Limits of the uniqueness probe.} When no row exists to drive a duplicate, Tier~A confirms a declared key by name against the catalog and, failing that, against the index and constraint definition text. Keys realized as a trigger-assigned sequence number, a composite that includes an identity column, a nullable column, or an EXCLUDE or partial constraint can be enforced and still read as missing; about half of the 97 uniqueness losses above are of this kind, and the verdicts stand as graded. A probe that drives the duplicate through the application's own write path would remove the class.

\section{Cross-Harness Comparison}\label{app:harness}

Because the coding-agent harness is part of the system under test (\S\ref{sec:setup}), a natural question is how much of a model's score is the model versus the harness. On a stratified random subset of 20 of the 89 tasks (sampled by consensus difficulty band, seed fixed and published), we rebuild all five models under a different agent, the OpenCode CLI, holding everything else fixed: a 40-minute wall, per-model endpoints and reasoning settings (Appendix~\ref{app:config}) except Opus, which runs without extended thinking in both arms, a fresh sandbox per attempt, the same hidden workloads, and the same frozen grader. Table~\ref{tab:harness} (\S\ref{sec:crossharness}) pairs the two harnesses within task; the OpenHands column is each model's 40-minute OpenHands attempts on these 20 tasks (for Opus, its default-configuration run), so both arms share the wall.

The comparison is stable where it matters and informative where it moves. Opus leads under both harnesses and OpenCode is better on average for every model except Kimi ($-5$ points), but the lower ranks reorder: Kimi is ahead of Sol on this subset under OpenHands, the reverse of the full-set order, and under OpenCode Qwen (56\%) passes DeepSeek (43\%) and nearly matches Kimi (57\%). Three of the five paired differences have intervals that include zero (Opus $+10$ $[-3, +23]$, Kimi $-5$, DeepSeek $+2$ percentage points). Sol gains $+17$ points $[+7, +28]$ (better on 10 tasks, worse on 1, sign-test $p=0.012$) without a build-time explanation, since every one of its OpenHands attempts produced a runnable application. The largest change is Qwen3.8-Max at $+23$ points (better on 13 of 20 tasks, worse on 3, sign-test $p=0.021$), and its cause is speed rather than reasoning: under OpenHands with a 40-minute wall, Qwen produced no runnable application on 28\% of these attempts, and under OpenCode on none. Across all five models OpenCode yielded a runnable application on all but four attempts (four Kimi builds). Under the 4-hour wall of the main evaluation, OpenHands Qwen passes 48\% of these attempts and lacks a runnable application on 4\%, and its paired difference to OpenCode falls to $+8$ points $[-4, +20]$. The separation the paper attributes to the business-logic tier therefore survives a change of harness; what a faster harness recovers under a short wall is chiefly the attempts a slower model would otherwise lose before its data-model logic is ever graded. Two caveats apply to DeepSeek under OpenCode. Its runs absorbed a provider rate-limit episode: HTTP 429 quota errors, retried with backoff, cost a median 3 and up to 22 minutes of the 40-minute wall on the 78 attempts whose retry log survives. And 10 attempts (8 failing) ended 10--31 minutes in, right after the agent ran \code{pkill -f node} or \code{kill \$(pgrep -f node)} to restart its server, a pattern that also matches the OpenCode process; they are graded as the agent left them. Its 43\% is therefore an undercount.

\begin{keeptogether}
\section{Grading-Artifact Taxonomy}\label{app:artifacts}

Table~\ref{tab:artifacts} gives the artifact classes found in the pilot audit of \S\ref{sec:validity}, with the mechanism and the fix that entered the frozen grader.

\noindent\begin{minipage}{\linewidth}
\captionof{table}{Full-stack grading-artifact taxonomy: comparison, dialect, or bookkeeping effects that can fail a correct application. Identifying these required adversarial review of real agent-built applications against the grader; we report them so others building execution-graded application benchmarks can pre-empt them.}\label{tab:artifacts}
\begin{center}
\scriptsize
\begin{tabularx}{\textwidth}{@{}L L L@{}}
\toprule
\textbf{Artifact class} & \textbf{Mechanism} & \textbf{Fix} \\
\midrule
Rendering-layer value re-check (earlier Tier C) & interface gate compared exact values through the rendering layer; commas, null dashes, labeled enums, and extra columns read as ``not wired''; the grader's own replay left typed inputs unfilled & wiring-only anchor evidence (\S\ref{sec:harness}); per-type input coercion in the driver \\
\addlinespace
Undisclosed grader dialect & gold arguments serialized in forms the contract never states: scientific notation (\code{1E+2}; 47 tasks, 1{,}110 values), language-specific list serializations (1 task, unwinnable), canonical enum tokens graded but never stated (\code{site\_based} where the brief says ``site-based'', \code{relative\_placement} for ``placed with relatives''; 5 tasks), months sent as full dates and timestamps in Postgres text form (26 tasks), login request shape unspecified & value-identical gold normalization (lists sent as JSON arrays); contract disclosure clauses; a refused category token is retried in its hyphen and space spellings and in the brief's own wording, a refused month as \code{YYYY-MM} and a refused timestamp in ISO~8601, and the form the application accepts is kept for the run; grader sends \code{Accept: application/json} and honors redirect cookies \\
\addlinespace
Brief-contradicting gold & the gold workload performs an action its own brief forbids: a plot sold before the care fund is pre-funded, a cancel from a state the brief excludes, a re-examination that shortens an interval, pay weeks named by a Thursday not a Monday, a dispatch below the top of the book, a release due before its holdback, a quiet \code{200} the contract calls wrong (7 tasks) & workload rewritten to respect the brief with each probe's tested property kept; a probe dropped only where no brief-legal input can pin it (2 probes); a repeat the brief leaves open accepts either a clean accept or a clean refusal \\
\addlinespace
Clock-dependent gold & a rule stated against ``today'' that no argument pins: the gold reads the operation's date (a charge date, a transfer time), a clock-reading application the grading date, months later; a load operation with no date that an application stamps with its clock (3 tasks) & accept cases use a boundary past any grading date (2099), refuse cases a boundary already past both readings; dates shifted wholesale where a dateless operation anchors the lifecycle \\
\addlinespace
Comparison intolerance & cents-rounded gold against a correct unrounded fold at $10^{-4}$ equality & strict-first compare, cent-rounding retry gated to $|n| \ge 0.1$ (rates keep full precision; off by a cent still fails) \\
\addlinespace
Verdict bookkeeping & stored pass contradicting the three tier booleans & pass recomputed from tier booleans as the single source of truth \\
\bottomrule
\end{tabularx}
\end{center}
\end{minipage}
\vspace{\baselineskip}
\end{keeptogether}

\section{Limitations and Open Problems}\label{app:limitations}

\textbf{Limitations.}
(1)~\emph{Reference-relative measurement.} Bands and failure signatures are properties of specific models under a specific harness, so downstream users must re-band per configuration. (2)~\emph{Trap masking.} Upstream defects, chiefly over-strictness, pre-empt designed traps, so headline scores understate per-model data-model coverage; read them with the first-failure decomposition (\S\ref{sec:signatures}). (3)~\emph{Property checks rather than proofs.} The checks catch the defects they target, not semantic equivalence in general, and the redundancy scan can be sensitive to column naming on one audited task. (4)~\emph{Dialect recurrence.} No contract-derivability lint gated construction (\S\ref{sec:validity}), so an artifact class that no pilot build exposed can remain. Because language models assisted in drafting the gold implementations, conventions a drafting model favors could also favor its own family; the control trio checks correctness, not stylistic neutrality. (5)~\emph{No brief-consistency lint.} Brief-contradicting golds (\S\ref{sec:validity}) were found by reading refusals against the brief; one that no model refused would go unnoticed.

\textbf{Open problems.}
The cross-harness comparison of \S\ref{sec:crossharness} runs one rung of a longer ladder; extending it to more agents at matched budgets would separate model capability from harness affordance, and we release the harness on a standard task format to make that cheap. A post-training study that adapts on the public set and evaluates on held-out failure and product families would test whether invariant reasoning generalizes, and product-isomorph families, in which the same invariants are stated with less explicit contracts, would add the implied-specification axis discussed in \S\ref{sec:discussion}.

\end{document}